\documentclass[aps,pra,reprint,superscriptaddress,showpacs,floatfix,nofootinbib]{revtex4-2}

\usepackage{amsmath,amssymb,graphicx,bm,upgreek}
\usepackage{braket}

\usepackage{booktabs} 
\usepackage{siunitx}  

\usepackage[dvipsnames]{xcolor}

\usepackage{subcaption}

\usepackage{tcolorbox}

\usepackage{tikz}
\usetikzlibrary{positioning,fit,backgrounds,calc,arrows.meta}

\usepackage[colorlinks=true,
linkcolor=blue,
citecolor=blue,
urlcolor=blue]{hyperref}

\usepackage{tabularx}

\newcommand{\sixj}[6]{\left\{ \begin{array}{ccc}
		#1 & #2 & #3 \\
		#4 & #5 & #6
	\end{array} \right\}}

\tcbset{
	myhighlightsbox/.style={
		colback=purple!10,     
		colframe=purple!50!black, 
		boxrule=0.5pt,
		arc=2pt,
		left=6pt,
		right=6pt,
		top=6pt,
		bottom=6pt
	}
}

\newcommand{\cmark}{\textcolor{green!60!black}{\checkmark}}
\newcommand{\xmark}{\textcolor{red}{\(\times\)}}
\newcommand{\pmark}{\textcolor{orange}{\(\checkmark\)}}
\newcommand{\commentwidth}{10cm}

\begin{document}
	
	\title{Theory and simulation of polychromatic laser guide star return flux}
	
	
	\author{Dominik Lentrodt}
	\affiliation{TOPTICA Projects GmbH, Lochhamer Schlag 19, 82166 Gr\"afelfing (Munich)}
	
	\author{Martin Enderlein}
	\affiliation{TOPTICA Projects GmbH, Lochhamer Schlag 19, 82166 Gr\"afelfing (Munich)}
	
	\author{Manuel Brekenfeld}
	\affiliation{TOPTICA Projects GmbH, Lochhamer Schlag 19, 82166 Gr\"afelfing (Munich)}
	
	\author{Sebastian Hepp}
	\affiliation{TOPTICA Projects GmbH, Lochhamer Schlag 19, 82166 Gr\"afelfing (Munich)}
	
	\author{Armin Zach}
	\affiliation{TOPTICA Projects GmbH, Lochhamer Schlag 19, 82166 Gr\"afelfing (Munich)}
	
	\author{Frank Lison}
	\affiliation{TOPTICA Projects GmbH, Lochhamer Schlag 19, 82166 Gr\"afelfing (Munich)}
	
	\begin{abstract}
		Polychromatic laser guide stars (pLGSs) promise a self-contained, on-axis measurement of the atmospheric tip/tilt, which conventional sodium laser guide stars cannot provide. Their feasibility hinges on the achievable return flux, in particular in the ultraviolet. Here, we develop a general and modular theoretical framework for the return flux of atomic ensembles driven by an arbitrary number of laser fields. The master equation is translated into matrix form analytically enabling efficient scans over large parameter spaces. Since monochromatic and polychromatic LGSs emerge as limiting cases of the same formalism, we benchmark our approach against the established models in the monochromatic case, finding excellent agreement. Applying the framework to continuous-wave two-color excitation of sodium at 589~nm and 569~nm, we investigate the dependence of the polychromatic return flux, in particular at 330~nm, on laser intensity, spot size, laser power, the power ratio between the two lasers, and the repumper fraction. A sufficiently small spot size in the mesosphere emerges as a key requirement, such that uplink precompensation may play a central role for the practical feasibility of polychromatic tip/tilt sensing.
	\end{abstract}
	
	\maketitle
	
	\tableofcontents
	
	\section{Introduction}
	Atmospheric turbulence limits the angular resolution of ground-based optical telescopes to the seeing limit of typically $0.5$--$1$~arcsec, far above the diffraction limit of modern $>$8m class apertures. Adaptive optics (AO) recovers near-diffraction-limited imaging by measuring the distorted wavefront of a bright reference source and correcting it in real time with a deformable mirror \cite{DaviesKasper2012}. Since sufficiently bright natural guide stars (NGSs) close to a given science target are not always available, artificial laser guide stars (LGSs) were proposed \cite{FoyLabeyrie1985,Happer1994}: a laser tuned to the sodium D$_2$ line at 589~nm resonantly excites atoms in the mesospheric sodium layer at an altitude of $\sim$90~km \cite{PfrommerHickson2014}, whose fluorescence provides a beacon in the sky. After early first demonstrations \cite{ThompsonGardner1987,Max1997}, sodium LGS AO entered routine science operation at the Keck Observatory in 2004 \cite{Wizinowich2006}. Today, sodium LGSs are standard equipment at all major large telescopes, including multi-laser facilities such as the Four-Laser Guide Star Facility at ESO's Very Large Telescope (VLT) \cite{BonacciniCalia2014} and, since 2025, LGSs on all four VLT unit telescopes for interferometry \cite{ESO2025_GRAVITYplus}. The upcoming extremely large telescopes rely on multi-LGS tomographic AO by design \cite{RigautNeichel2018}. On the technology side, the bulky dye lasers of early systems \cite{Friedman1995,Rabien2004} have been replaced by robust continuous-wave (CW) sources based on frequency-doubled Raman fiber amplifiers \cite{Feng2009,Taylor2010,BonacciniCalia2010}, with state-of-the-art commercial systems delivering $>20$~W and prototypes exceeding $100$~W at 589~nm \cite{EnderleinLison2026}. Beyond astronomy, sodium LGSs are increasingly considered for ground-to-space optical communication and space situational awareness \cite{EnderleinLison2026,Hartley2026}.
	
	A fundamental limitation of current LGSs is that they cannot be used to measure the global wavefront tilt (tip/tilt) \cite{RigautGendron1992}. The laser beam traverses the turbulent atmosphere on its way up, such that the LGS position in the sky wanders depending on the atmospheric turbulence. The returning fluorescence experiences approximately the same tilt on its way down, such that the two contributions cancel and the apparent LGS position as seen from the telescope does not resolve the atmospheric tip/tilt --- which is, however, the dominant contribution to the wavefront error. All operational LGS AO systems therefore rely on an additional NGS for tip/tilt sensing \cite{Wizinowich2006,RigautNeichel2018}. This tip/tilt star can be considerably fainter than an NGS used for full high-order correction, in particular if its image is sharpened by the LGS AO correction and sensed in the near infrared \cite{EllerbroekTyler1998,vanDam2022}. It must, however, lie within the isokinetic patch around the science target, which restricts the sky coverage, especially at high galactic latitudes \cite{EllerbroekTyler1998,Fusco2006}. At visible wavelengths, where the isokinetic angle is small, the probability of finding a suitable tip/tilt star becomes low, restricting the usage of LGS AO in the visible domain \cite{RigautGendron1992,Foy2010}. For uplink applications, e.g.~AO precompensation of optical feeder links to satellites, the tip/tilt must be measured along the point-ahead direction, where in general no natural reference is available~\cite{Hartley2026,Barrett2026,EnderleinLison2026}.
	
	Several approaches have been proposed to retrieve the tip/tilt without, or with reduced, reliance on NGSs. \textit{Polychromatic} LGSs (pLGSs) \cite{Foy1995} exploit the dispersion of air: the tilt scales with the wavelength-dependent refractivity of air, such that the differential tilt between LGS images at two widely separated wavelengths is proportional to the absolute tilt \cite{Foy1995,Ciddor1996}.
	
	In sodium, polychromatic emission can be generated by two-photon excitation of the 4D$_{5/2}$ level via the 3P$_{3/2}$ level using lasers at 589~nm and 569~nm. The subsequent radiative cascade, e.g.~via the 4P$_{3/2}$ level, emits light at wavelengths from 330~nm to 2.3~$\upmu$m, where the most promising tip/tilt retrieval schemes involve the 330~nm emission in combination with 589~nm, 569~nm or 2.3~$\upmu$m~\cite{Foy1995,Foy2010,EnderleinLison2026,Hellemeier2026}. Since the differential tilt is only a small fraction of the tilt itself, a high return flux, in particular in the ultraviolet, is required \cite{Schoeck2002}.
	
	Alternative approaches to tip/tilt sensing include geometric methods, in which auxiliary telescopes observe the elongated LGS plume from a different perspective against background stars \cite{Ragazzoni1995}. This idea has recently been demonstrated on sky for uplink tilt precompensation in the LATTE experiment \cite{Hartley2026}, but requires auxiliary telescopes at large baselines. Further proposals exploit the propagation delay of the laser light to the sodium layer \cite{Ragazzoni1996}, which relaxes but does not remove the NGS requirement, tomographic retrieval from multiple LGSs \cite{Reeves2016}, which provides little correction in the presence of strong low-altitude turbulence, differential arrival times of a pulsed LGS at spatially separated detectors \cite{Barrett2026}, which requires picosecond timing resolution, and horizontal structures in the sodium density \cite{Holdorf2024}, which depend on mesospheric conditions. Recently, utilizing aperture size diversity has been suggested \cite{Jouve2026}. Among these approaches, the pLGS is unique in being a fully self-contained, on-axis method that requires neither natural reference stars --- other than potentially a faint truth sensor --- nor auxiliary infrastructure. The price is a considerably more complex laser system and atomic excitation scheme, such that the central figure of merit for its feasibility is the achievable polychromatic return flux \cite{GuilletdeChatellus2008,EnderleinLison2026}. The main point of this paper is to develop a comprehensive theoretical model to predict, optimize and characterize the latter.
	
	Following the original proposal \cite{Foy1995}, pLGSs were investigated experimentally in a series of campaigns led by Foy and coworkers. Using the AVLIS pulsed dye laser system at the Lawrence Livermore National Laboratory with a total average power of $\approx$350~W at 589~nm and 569~nm for two-photon excitation, photometric measurements of the 330~nm return flux excitation of mesospheric sodium were performed \cite{Foy2000}. The PASS-2 experiment at Pierrelatte, France, subsequently performed photometry of the return flux at 330~nm, 569~nm, and 589~nm for different laser configurations \cite{Schoeck2000}. The ELP-OA program set out to build a full pLGS AO demonstrator at the 1.52~m telescope of the Observatoire de Haute-Provence based on two pulsed dye lasers with $2\times22$~W average power at the mesosphere \cite{Foy2010}, but was not pursued further. As an alternative excitation scheme, one-photon excitation of the 4P$_{3/2}$ level at 330~nm has been proposed \cite{Pique2006}, and different excitation schemes have recently been compared \cite{BolbasovaLukin2022,Bobrovnikov2024}. All experiments so far relied on pulsed dye lasers, since high peak intensities were considered necessary for efficient two-photon excitation and no suitable high-power source at 569~nm was available \cite{GuilletdeChatellus2008}. The wavelength agility of Raman fiber amplifier technology now enables high-power CW lasers at 569~nm as well, and first on-sky experiments with CW bichromatic excitation at 589~nm and 569~nm are being pursued \cite{EnderleinLison2026}.
	
	For the monochromatic sodium LGS, return flux modeling has matured into a routine tool for the design and optimization of LGS facilities. Early analyses based on rate equations and simplified level schemes \cite{Milonni1998} were extended to CW excitation including the geomagnetic field, atomic recoil, and collisions \cite{Milonni1999}. The geomagnetic field was shown to substantially reduce the benefit of optical pumping depending on the pointing direction \cite{Moussaoui2009}. The current state-of-the-art model by Holzl\"ohner \textit{et al.} \cite{Holzloehner2010} solves the optical Bloch equations for the full hyperfine and Zeeman structure of sodium, including motional processes in the mesospheric gas. It builds on density matrix methods for atomic vapors \cite{Rochester2010_PhD} and is implemented in the Mathematica package LGSBloch \cite{Rochester_ADM}. This framework has been extended to pulsed lasers \cite{Rochester2012} and frequency-chirped lasers \cite{PedrerosBustos2020}. For the CW case, it has been validated against laboratory measurements in sodium vapor cells \cite{Bustos2016} and on-sky observations \cite{Holzloehner2016,Hellemeier2022}. LGSBloch is also widely used beyond return flux optimization, e.g.~to assess tip/tilt retrieval schemes \cite{Holdorf2024}, and density matrix modeling of mesospheric sodium has been applied to other excitation schemes, e.g.~for photometric calibration \cite{Albert2021}. The equations of motion underlying these models are generated by symbolic algebra with the AtomicDensityMatrix package for Mathematica \cite{Rochester_ADM}. This also holds for the recent Python package pyLGS, in which each new excitation scheme requires a symbolically pre-generated equation system \cite{Rochester_pyLGS}.
	
	Return flux models for pLGSs were developed for pulsed excitation based on Bloch and rate equations \cite{GuilletdeChatellus2008,Pique2006}. In that regime, processes central to CW LGSs --- such as optical pumping on long time scales, velocity-changing collisions, recoil, atomic transit, and Larmor precession induced by the geomagnetic field --- play a minor role. A full model of CW polychromatic excitation at the level of detail established for the monochromatic LGS has, to our knowledge, not been available.
	
	In this paper, we develop a general theoretical and computational framework for the return flux of arbitrary atomic LGSs driven by an arbitrary number of laser fields, and apply it to the CW bichromatic pLGS based on excitation at 589~nm and 569~nm. Our approach has three central features. First, it is \textit{general}: monochromatic and polychromatic LGSs emerge as limiting cases of the same formalism, such that switching between them only requires adding or removing laser fields. This allows us to benchmark the polychromatic simulations directly against the well-established monochromatic case. Second, it is \textit{fully modular}: atoms, levels, transitions, laser fields, decays, and further interactions are independent building blocks, such that levels and processes can be added, removed, or exchanged without re-deriving the equations of motion. Third, the master equation is translated into matrix form \textit{analytically} without the need for symbolic algebra, and enables efficient scans over large parameter spaces. The physical effects included in our approach are summarized in Table~\ref{table:effect_overview}.
	
	The paper is organized as follows. The bichromatic CW excitation setup and the level scheme of sodium are introduced in Sec.~\ref{sec::setup}. In Sec.~\ref{sec:theory}, we derive the theoretical model, starting from the dynamics of a single atom driven by multiple laser fields, including hyperfine structure, spontaneous decay, laser linewidth, and magnetic fields. We then extend the model to the velocity ensemble and gas cloud physics in the mesosphere, including Doppler shifts, recoil, atomic exchange, and velocity-changing collisions, building on and generalizing the approach in LGSBloch \cite{Holzloehner2010,Rochester2010_PhD}. The calculation of the return flux together with light transport and geometric averaging are formulated based on the steady-state resulting from the velocity-ensemble master equation. Section~\ref{sec:simulation} describes the numerical implementation, in particular the direct construction of the Liouvillian matrix and the concept of Liouvillian primitives. Our method is benchmarked against LGSBloch in the monochromatic limit in Sec.~\ref{sec:benchmark}. In Sec.~\ref{sec::results}, we present results for the polychromatic return flux, focusing on the 330~nm emission and its dependence on intensity, spot size, laser power, and the power and repumper fractions. Detailed derivations and the simulation parameters are provided in the appendices.
	
	\section{Bichromatic CW excitation setup}\label{sec::setup}
	\begin{figure*}[ht]
		\centering
		\includegraphics[width=0.8\textwidth]{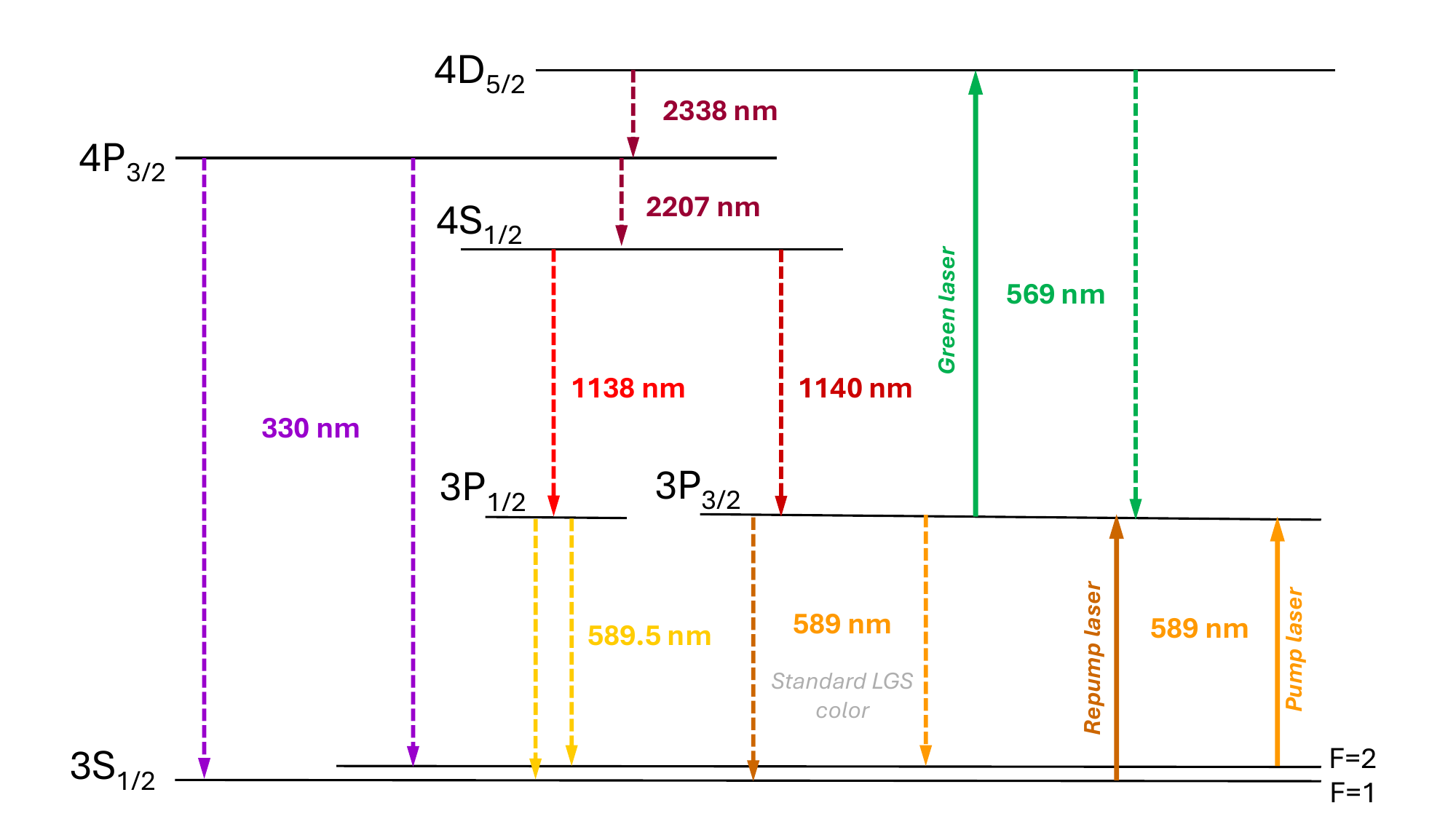}
		\caption{Atomic fine structure of sodium with the relevant levels, laser fields (solid lines) and decay channels (dashed lines). Hyperfine and magnetic substructure is not shown for illustration purposes, but fully accounted for in the simulation. Among the return colors, the 330~nm emission is most promising for tip/tilt correction. Figure adapted from \cite{Ottobeuren2026_inprep} and modified.}
		\label{fig::level_scheme_polychromatic}
	\end{figure*}
	
	In this paper, we focus on the two-laser excitation scheme using a 569~nm laser for the excitation to sodium's 4D$_{5/2}$ level together with a 589~nm laser. As in the monochromatic LGS \cite{Holzloehner2010,Milonni1999}, the 589~nm laser is modulated to create a sideband shifted by $1.7133$~GHz --- the so-called repumper, which serves to recover population lost to the F=1 ground state. The amount of the repump sideband is characterized by the repumper fraction
	\begin{align}
	q_\mathrm{y} = \frac{P_\mathrm{repump}}{P_\mathrm{yellow}} = \frac{P_\mathrm{repump}}{P_\mathrm{pump} + P_\mathrm{repump}} \,.
	\end{align}
	Note that there may be two sidebands, one of which is usable, or only a single sideband, depending on the laser design \cite{EnderleinLison2026}. In both cases, $P_\mathrm{repump}$ is only the power in the usable sideband. The other sideband is neglected, since it only pumps far detuned atoms.
	
	Similarly, the ratio of green laser to the total power is characterized by
	\begin{align}
	q_\mathrm{g} = \frac{P_\mathrm{green}}{P_\mathrm{yellow} + P_\mathrm{green}} \,.
	\end{align}
	
	The atomic fine structure of sodium with the driving lasers and relevant levels in this energy range is shown in Fig.~\ref{fig::level_scheme_polychromatic}. Hyperfine and magnetic sublevels are fully accounted for in the simulation, but not fully resolved in the figure for simplicity. Sodium further features 4D$_{3/2}$, 4P$_{1/2}$, 3D$_{3/2}$, and 3D$_{5/2}$ levels in this energy range, which are not shown in Fig.~\ref{fig::level_scheme_polychromatic} and ignored in the simulation result presented in this paper, but were tested to be negligible.
	
	Further illustrations of the hyperfine and magnetic substructure relevant for the excitation scheme and the decay cascade producing the 330~nm photons are provided in Appendix~\ref{app:level_illu}.
	
	\section{Theory}\label{sec:theory}
	\renewcommand{\arraystretch}{1.4}
	\begin{table*}[b]
		\begin{tabular}{|l|c|c|l|}
			\hline
			\textbf{Effect/Feature} & \textbf{Included?} & \textbf{Section} & \textbf{Comments} \\
			\hline
			
			\textbf{Atomic structure} & & & \\
			
			\quad Hyperfine structure & \cmark & \ref{sec:bare_atom} & \parbox[t]{\commentwidth}{\raggedright Full hyperfine structure included; customizable.} \\
			
			\quad {Vacuum decay} & \cmark & \ref{sec:vacuum_decay} & \parbox[t]{\commentwidth}{\raggedright Lindblad decay within the Born-Markov and secular approximations.} \\
			\qquad \textit{Spontaneous decay} & \cmark & \ref{sec:vacuum_decay} & \parbox[t]{\commentwidth}{\raggedright Diagonal terms included.} \\
			\qquad \parbox[t]{4cm}{\raggedright \textit{Cross-level decay}} & \pmark & \ref{sec:vacuum_decay} & \parbox[t]{\commentwidth}{\raggedright Off-diagonal terms included if hyperfine level spacing less than the linewidth according to secular approximation. A more complete treatment would use the Redfield equation.} \\
			
			\quad Photon emission & \cmark & \ref{sec::return_flux} & \parbox[t]{\commentwidth}{\raggedright Emitted photons computed from the atomic state.} \\
			\qquad \textit{Spontaneous emission} & \cmark & \ref{sec::return_flux} & \parbox[t]{\commentwidth}{\raggedright Directionally resolved, treated approximately via fluorescence operator.} \\
			\qquad \textit{Stimulated emission} & \xmark & & \parbox[t]{\commentwidth}{\raggedright Feedback from the emitted radiation field currently not included.} \\
			
			\quad Static magnetic fields & \cmark & \ref{sec:magnetic_fields} & \parbox[t]{\commentwidth}{\raggedright Full interaction Hamiltonian included, spanning anomalous Zeeman, Paschen-Back, Breit-Rabi and intermediate regimes.} \\
			\quad Static electric fields & \xmark & & \parbox[t]{\commentwidth}{\raggedright Currently not included, extension possible.} \\
			
			\textbf{Lasers} & & & \\
			\quad {Polarization} & \cmark & \ref{sec:mult_laser_field_driving} & \parbox[t]{\commentwidth}{\raggedright } \\
			\quad {Linewidth} & \pmark & \ref{sec:laser_linewidth} & \parbox[t]{\commentwidth}{\raggedright Included via quantum statistical approach (Lorentzian approximation). Time-dependent extension to other lineshapes possible.} \\
			\quad Multiple laser fields & \cmark & \ref{sec:mult_laser_field_driving} & \parbox[t]{\commentwidth}{\raggedright Multiple laser fields within the rotating-wave approximation.} \\
			\qquad \textit{Phase relations between lasers} & \cmark & \ref{sec:laser_linewidth} & \parbox[t]{\commentwidth}{\raggedright Included within the linewidth model.} \\
			\quad Laser driving & \cmark & \ref{sec:mult_laser_field_driving} & \parbox[t]{\commentwidth}{\raggedright } \\
			\qquad \textit{Coherent dipole driving} & \cmark & \ref{sec:mult_laser_field_driving} & \parbox[t]{\commentwidth}{\raggedright Laser driving within the dipole approximation.} \\
			\qquad \textit{Higher-order transitions} & \xmark & & \parbox[t]{\commentwidth}{\raggedright Currently not included, but extension possible.} \\
			\qquad \textit{AC Stark shift} & \cmark & \ref{sec:mult_laser_field_driving} & \parbox[t]{\commentwidth}{\raggedright Automatically included via dynamical approach.} \\
			\qquad \textit{Bloch-Siegert shift} & \xmark & & \parbox[t]{\commentwidth}{\raggedright Not included.} \\
			\qquad \textit{Multi-photon transitions} & \cmark & \ref{sec:mult_laser_field_driving} & \parbox[t]{\commentwidth}{\raggedright Direct \& sequential multi-photon transitions included.} \\
			\qquad \textit{Relativistic effects} & \xmark & & \parbox[t]{\commentwidth}{\raggedright Not included.} \\
			\qquad \textit{Photon correlations} & \xmark & & \parbox[t]{\commentwidth}{\raggedright Not included due to semi-classical approach.} \\
			
			\quad {Chirping} & \xmark & & \parbox[t]{\commentwidth}{\raggedright Currently not included, time-dependent extension possible.} \\
			
			\textbf{Gas cloud physics} & & & \\
			\quad Motional detuning & \pmark & & \parbox[t]{\commentwidth}{\raggedright } \\
			\qquad \textit{Temperature (Doppler detuning)} & \cmark & \ref{ref:doppler} & \parbox[t]{\commentwidth}{\raggedright Included via Maxwell-Boltzmann distribution.} \\
			\qquad \textit{Vertical winds} & \pmark & & \parbox[t]{\commentwidth}{\raggedright Included, but not used in investigated examples.} \\
			\quad Atomic transit & \cmark & \ref{sec:transit} & \parbox[t]{\commentwidth}{\raggedright Atom exchange due to transit through the laser beam.} \\
			\quad Recoil & \pmark & \ref{sec:recoil} & \parbox[t]{\commentwidth}{\raggedright Recoil included approximately as in \cite{Holzloehner2010}.} \\
			\quad Velocity-changing collisions & \cmark & \ref{sec:vccs} & \parbox[t]{\commentwidth}{\raggedright Velocity-changing collisions included as in \cite{Holzloehner2010}.} \\
			\quad Collisional spin-relaxation & \xmark & & \parbox[t]{\commentwidth}{\raggedright ``S-damping'' \cite{Happer1987,Holzloehner2010} currently not included.} \\
			
			\textbf{Light transport} & & & \\
			\quad Mesospheric beam-profile & \cmark & \ref{sec:beam_profile} & \parbox[t]{\commentwidth}{\raggedright Averaging over excitation intensities in the mesosphere.} \\
			\qquad \textit{Transversal Gauss profile \& focusing} & \cmark & \ref{sec:beam_profile} & \parbox[t]{\commentwidth}{\raggedright} \\
			\qquad \textit{Beam cone} & \cmark & \ref{sec:beam_profile} & \parbox[t]{\commentwidth}{\raggedright Included, height variation not always accounted for in modeling.} \\
			\qquad \textit{Full Gauss beam} & \pmark & & \parbox[t]{\commentwidth}{\raggedright Can be included, but not investigated in examples.} \\
			\qquad \textit{Multi-spot geometry} & \pmark & & \parbox[t]{\commentwidth}{\raggedright Different spot sizes, non-perfect alignment, and other effects for multi-laser excitation included, but not investigated here.} \\
			
			\quad {Atmosphere propagation} & \cmark & \ref{sec::atmospheric_prop} & \parbox[t]{\commentwidth}{\raggedright} \\
			\qquad \textit{Linear loss} & \cmark & \ref{sec::atmospheric_prop} & \parbox[t]{\commentwidth}{\raggedright Absorption, Rayleigh scattering, etc.~included.} \\
			\qquad \textit{Seeing} & \xmark & & \parbox[t]{\commentwidth}{\raggedright Seeing \& speckle pattern currently not included, extension possible.} \\
			
			\hline
		\end{tabular}
		\caption{Table summarizing the physical effects included in the theoretical approach presented in this paper.}\label{table:effect_overview}
	\end{table*}
	
	Our theoretical approach is based on master equations for the density matrix of the atomic ensemble, also known as optical Bloch equations.
	
	In the following, we describe the formalism on a physical level, defining the processes and how they are modeled mathematically. We first outline the setup for an individual atom, including atomic structure, magnetic interaction, and laser fields in Sec.~\ref{sec:atomic_dynamics}. The equations for an atomic ensemble (including the atomic state and its velocity distribution) and the associated gas cloud physics is subsequently constructed in Sec.~\ref{sec:ensemble}. Light transport and geometric averaging procedures are described in Sec.~\ref{sec:light_transport}. Detailed derivations are provided in Appendices~\ref{app:rot_wave}--\ref{app:fluorescence_op_derivation}.

	An overview of the processes and effects included in our formalism is given in Table~\ref{table:effect_overview}.
	
	\subsection{Atomic dynamics}\label{sec:atomic_dynamics}
	The dynamics of an individual atom driven by the laser fields of the pLGS setup (see Sec.~\ref{sec::setup}) and influenced by spontaneous emission, magnetic field interaction, and other processes, is modeled by a standard Markovian master equation for the atomic density matrix $\rho$, which reads \cite{Breuer2002_BOOK,Lindblad1976}
	\begin{align}
		\dot{\rho} = -\frac{i}{\hbar} \big[ H; \rho \big] + \mathcal{D}[\rho] \,, \label{eq:master_def}
	\end{align}
	where $H$ is the atomic Hamiltonian (encoding e.g.~the bare level oscillation, laser field drive, and magnetic field interaction) and $\mathcal{D}$ is a dissipator \cite{Lindblad1976,Breuer2002_BOOK} (encoding e.g.~spontaneous emission).
	
	In the following, we derive the mathematical description for each process in the Hamiltonian and dissipator. While most of this theory is standard in the literature (see e.g.~\cite{Steck2012_QONotes}), our formulation emphasizes \textit{modularity} to enable application to any atom and laser field configuration.
	
	To this end, we define an object-oriented structure. An \textit{atom} is given by its \textit{levels} and \textit{transitions} between them. The transitions can then be driven by \textit{laser fields} or affected by \textit{decays}, both of which are separate objects. \textit{Interactions}, such as magnetic fields, can be included as additional processes.
	
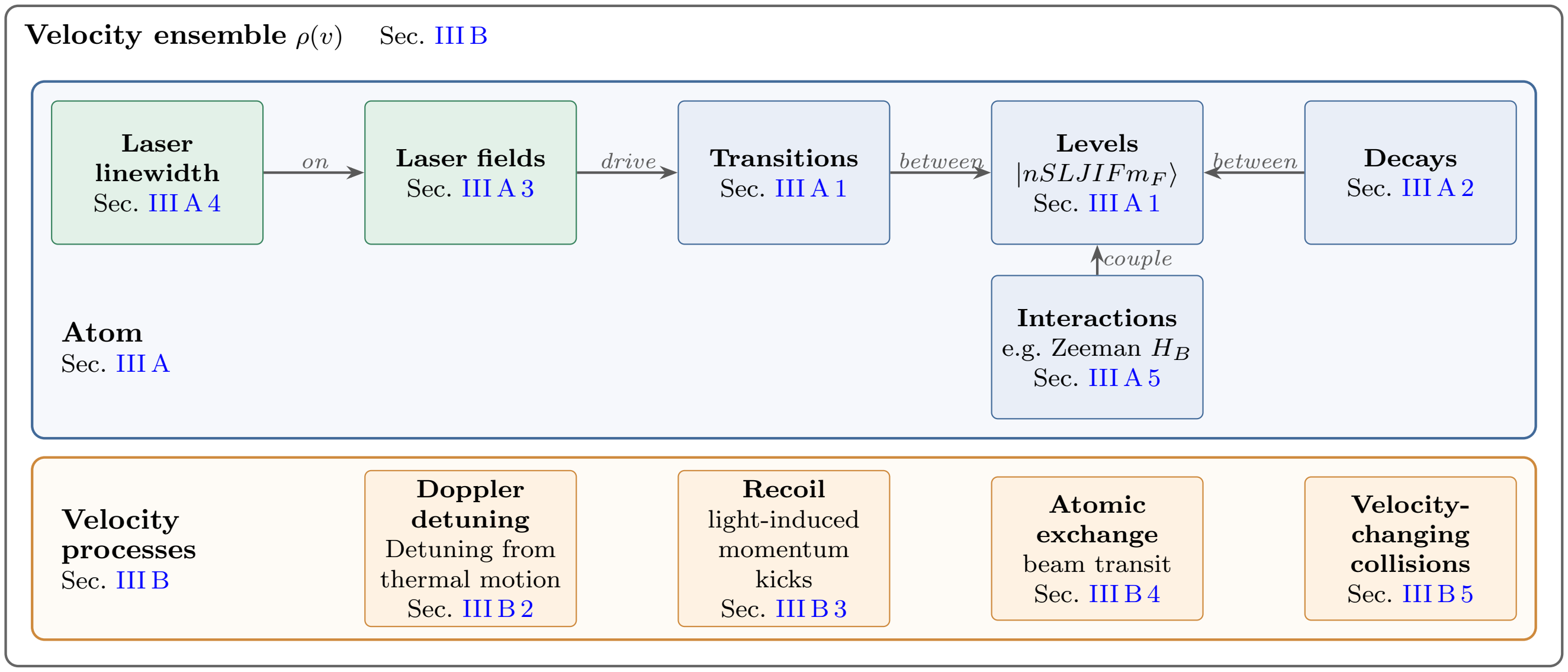
\begin{figure*}[t]
		\centering
		\begin{tikzpicture}[
			font=\footnotesize,
			obj/.style={draw, rounded corners=2pt, align=center, text width=2.15cm, minimum height=1.6cm, inner sep=3pt},
			atomobj/.style={obj, fill=NavyBlue!8, draw=NavyBlue!70!black},
			laserobj/.style={obj, fill=ForestGreen!10, draw=ForestGreen!70!black},
			velobj/.style={obj, fill=BurntOrange!10, draw=BurntOrange!80!black},
			title/.style={align=left, text width=2.15cm, inner sep=3pt},
			container/.style={draw, rounded corners=4pt, thick, inner sep=6pt},
			rel/.style={-{Stealth[length=2mm]}, thick, black!65},
			rellabel/.style={font=\scriptsize\itshape, inner sep=1pt},
			]
			
			\node[laserobj] (linewidth) at (0,0) {\textbf{Laser linewidth}\\ Sec.~\ref{sec:laser_linewidth}};
			\node[laserobj] (lasers) at (3.5,0) {\textbf{Laser fields}\\ Sec.~\ref{sec:mult_laser_field_driving}};
			\node[atomobj] (transitions) at (7.0,0) {\textbf{Transitions}\\ Sec.~\ref{sec:bare_atom}};
			\node[atomobj] (levels) at (10.5,0) {\textbf{Levels}\\ $\ket{nSLJIFm_F}$\\ Sec.~\ref{sec:bare_atom}};
			\node[atomobj] (decays) at (14.0,0) {\textbf{Decays}\\ Sec.~\ref{sec:vacuum_decay}};
			\node[atomobj] (interactions) at (10.5,-1.95) {\textbf{Interactions}\\ e.g.~Zeeman $H_B$\\ Sec.~\ref{sec:magnetic_fields}};
			\node[title, anchor=west, text width=6cm] (atomtitle) at (linewidth.west |- interactions) {{\small\textbf{Atom}}\\ Sec.~\ref{sec:atomic_dynamics}};
			
			\draw[rel] (linewidth) -- node[rellabel, above] {on} (lasers);
			\draw[rel] (lasers) -- node[rellabel, above] {drive} (transitions);
			\draw[rel] (transitions) -- node[rellabel, above] {between} (levels);
			\draw[rel] (decays) -- node[rellabel, above] {between} (levels);
			\draw[rel] (interactions) -- node[rellabel, right] {couple} (levels);
			
			\node[title] (veltitle) at (0,-4.2) {{\small\textbf{Velocity processes}}\\ Sec.~\ref{sec:ensemble}};
			\node[velobj] (doppler) at (3.5,-4.2) {\textbf{Doppler detuning}\\ Detuning from thermal motion\\ Sec.~\ref{ref:doppler}};
			\node[velobj] (recoil) at (7.0,-4.2) {\textbf{Recoil}\\ light-induced\\ momentum kicks\\ Sec.~\ref{sec:recoil}};
			\node[velobj] (transit) at (10.5,-4.2) {\textbf{Atomic\\ exchange}\\ beam transit\\ Sec.~\ref{sec:transit}};
			\node[velobj] (vccs) at (14.0,-4.2) {\textbf{Velocity-changing collisions}\\ Sec.~\ref{sec:vccs}};
			
			\begin{scope}[on background layer]
				\node[container, draw=NavyBlue!70!black, fill=NavyBlue!3, fit=(linewidth)(decays)(interactions)] (atom) {};
				\node[container, draw=BurntOrange!80!black, fill=BurntOrange!3, fit=(veltitle)(vccs)] (velproc) {};
				\coordinate (enstop) at ($(atom.north west)+(0,0.55)$);
				\node[container, draw=black!60, inner sep=8pt, fit=(atom)(velproc)(enstop)] (ensemble) {};
			\end{scope}
			\node[anchor=north west, inner sep=6pt] at (ensemble.north west) {{\small\textbf{Velocity ensemble}} $\rho(v)$ \quad Sec.~\ref{sec:ensemble}};
		\end{tikzpicture}
		\caption{Object hierarchy of our modular formalism. The velocity ensemble contains an atom and velocity processes. The atom is defined by its levels and the transitions between them. Decays and interactions (such as the Zeeman interaction) act between levels, laser fields drive transitions, and the laser linewidth acts on the laser fields. Arrows indicate which object each component refers to. Section numbers point to the description of each concept in the text.}
		\label{fig:object_hierarchy}
	\end{figure*}

	The resulting object hierarchy, including its extension to the velocity ensemble described in Sec.~\ref{sec:ensemble}, is sketched in Fig.~\ref{fig:object_hierarchy}.
	
	\subsubsection{Bare atomic structure}\label{sec:bare_atom}
	\paragraph{Level Hamiltonian} --- The Hamiltonian for the bare atom (without laser fields or other interactions) is trivially given by
	\begin{align}
		H_0 &= \sum_{n \in \mathrm{levels}} \omega_n \ket{n}\bra{n} \,. \label{eq:H0_def}
	\end{align}
	While this expression is in principle general, it assumes that the atomic structure has been solved by other means. Taking an ab initio perspective, the physics involved in this step may be complicated depending on the atom. In practice, however, the level structure of many atoms is known from experiment and tracked in comprehensive data bases (e.g.~\cite{Steck_Sodium,NIST_ASD}). In particular for sodium relevant to laser guide stars, the level structure is known very well.
	
	\paragraph{Hyperfine structure} --- Usually, however, only the fine structure is indicated directly in the databases \cite{Steck_Sodium,NIST_ASD}. The properties of hyperfine levels are then calculated from hyperfine constants, since they can be difficult to measure directly and are often within the linewidth of the state.
	
	Focusing on the example of alkali atoms, good quantum numbers for fine structure are the principal quantum number of the active electron $n$, the electron spin $S$, the orbital angular momentum $L$, the total angular momentum $J$ (orbital and spin), and the nuclear spin $I$. These quantum numbers are also encoded in the spectroscopic notation $n ^{2S+1}L_J$. These levels, however, are degenerate and include substructure (states of different $m_J$).

	For hyperfine structure, the degeneracy is lifted and $m_J$ is no longer a good quantum number and usually replaced by the total angular momentum $F$ (combining $J$ and $I$). Note that $I$ is fixed for a given nucleus/isotope, e.g. $I=3/2$ for $^{23}\text{Na}$. $F$ takes values in integer steps in the range $|J-I|\leq F \leq J+I$.
	
	Note that the resulting levels are again still degenerate. The sub-levels can be labeled e.g.~by the magnetic quantum number $m_F$. This degeneracy is lifted e.g.~by magnetic fields. In the literature, one often introduces new quantum numbers for certain regimes of the magnetic field interaction and thereby pre-diagonalizes the Hamiltonian. In our approach, we use as a fixed basis of $\ket{n S L J I F m_F}$ states with a quantization axis defined by the laser field (see also Sec.~\ref{sec:quantization_axis} below) and treat e.g.~general magnetic fields as an interaction between them. That is, the Hamiltonian is not pre-diagonalized.
	
	The formula for the hyperfine energy shift is then (see e.g.~Eq.~(7.134) in \cite{Steck2012_QONotes})
	\begin{widetext}
		\begin{align}
			\Delta E_\mathrm{hfs} =& \frac{1}{2} A_\mathrm{hfs} K + B_\mathrm{hfs} \frac{\frac{3}{2}K(K + 1) - 2I(I + 1)J(J + 1)}{4I(2I - 1)J(2J - 1)} \nonumber
			\\
			&+ C_\mathrm{hfs} \frac{5K^2
				(K/4 + 1) + K[I(I + 1) + J(J + 1) + 3] - 3I(I + 1)J(J + 1) - 5I(I + 1)J(J + 1)}{I(I - 1)(2I - 1)J(J - 1)(2J - 1)} + \dots \,,
		\end{align}
	\end{widetext}
	where (Eq.~(7.129) in \cite{Steck2012_QONotes})
	\begin{align}
		K = F(F+1) - I(I+1) - J(J+1) \,.
	\end{align}
	The relevant hyperfine constants for the fine level are the dipole constant $A_\mathrm{hfs}$, the quadrupole constant $B_\mathrm{hfs}$, the octupole constant $C_\mathrm{hfs}$, and so on. However, already the octupole contribution $C_\mathrm{hfs}$ is usually tiny. We only consider the two leading orders --- that is the $A_\mathrm{hfs}$ and $B_\mathrm{hfs}$ contributions --- in our approach.
	
	\paragraph{Transition dipole moments} --- Dipole moments for different fine or hyperfine transitions are typically computed from the \textit{reduced dipole moment} via the Wigner-Eckart theorem. The reduced dipole moment is measured and tabulated \cite{Steck_Sodium,NIST_ASD}, often indirectly via a decay rate or lifetime.
	
	For example, Steck \cite{Steck_Sodium} tabulates the reduced dipole moments $\langle{J}||e\mathbf{r}||{J'}\rangle$ for sodium [Table~7 in \cite{Steck_Sodium}], which are calculated from lifetimes $\tau$ using [Eq.~38 in \cite{Steck_Sodium}]
	\begin{align}
		\frac{1}{\tau} = \frac{\omega_0^3}{3\pi\epsilon_0\hbar c^3} \frac{2J+1}{2J'+1} \langle{J}||e\mathbf{r}||{J'}\rangle \,. \label{eq:reduced_dp_moment_Def}
	\end{align}
	
	
	For a transition $l$, explicitly $\ket{n_g,L_g,J_g,I,F_g,m_g}\rightarrow\ket{n_e,L_e,J_e,I,F_e,m_e}$ with the shorthand $e=e(l)$, $g=g(l)$, the dipole moment in the spherical basis is [see Eq.~(7.414) in \cite{Steck2012_QONotes} or Eq.~(52) in \cite{Steck_Sodium}]
	\begin{widetext}
		\begin{align}
			d^*_{l,q} = (-1)^{F_e + J_g + 1 + I} \sqrt{(2F_e + 1)(2J_g+1)} \langle F_g m_g | F_e m_e; 1 (m_g-m_e)\rangle \sixj{J_e}{J_g}{1}{F_g}{F_e}{I} \langle{J_g}||e\mathbf{r}||{J_e}\rangle \delta_{q,m_g-m_e} \,. \label{eq::dipole_moment_hyperfine}
		\end{align}
	\end{widetext}
	Note that the conjugate arises since in our convention, $\mathbf{d} = \bra{e}\hat{\mathbf{d}}\ket{g}$. Further note that the quantum numbers $n, L, I$ are not always written out explicitly, such that the reduced dipole moment $\langle{J}||e\mathbf{r}||{J'}\rangle$ is to be understood between the appropriate levels.
	
	The spherical basis vectors are defined by \cite{Steck2012_QONotes}
	\begin{align}
		\mathbf{\hat{e}}_{\pm 1} &:= \mp \frac{\hat{x} \pm i\hat{y}}{\sqrt{2}}\,,
		\\
		\mathbf{\hat{e}}_0 &:= \hat{z} \,,
	\end{align}
	such that a vector --- e.g.~the dipole moment $\mathbf{d}$ --- can be decomposed as [Eq.~(7.190) in \cite{Steck2012_QONotes}]
	\begin{align}
		\mathbf{d} = \sum_q d_q \mathbf{\hat{e}}^*_q \,.
	\end{align}

	\paragraph{Quantization axis}\label{sec:quantization_axis} --- Often, the quantization axis for the atomic basis (i.e.~which states are labeled by $m_F$) is chosen along the direction of an externally applied magnetic field. This choice is convenient to obtain good quantum numbers \textit{including} the magnetic field, i.e.~the resulting states are eigenstates of the atomic and magnetic field Hamiltonian together. This approach provides direct intuition in certain limits, e.g.~weak or strong magnetic fields, which yield different sets of basis states.
	
	Since we will be interested in general magnetic fields at oblique angles to the laser field, it is more convenient to choose a \textit{fixed basis} independent of the magnetic field. The effect of the magnetic field is then included as an interaction / coupling Hamiltonian between these states. In addition to being general, the fixed basis has the advantage that state populations can be compared directly.
	
	We choose the  $\ket{n S L J I F m_F}$ basis to be oriented along the driving lasers' propagation direction. That is, the $z$-direction along the propagation direction of the laser is our quantization axis. This choice further has the advantage that only the $\sigma^\pm$ transitions are driven (circular light polarization drives individual $\sigma^\pm$ transitions, linear or elliptical light polarization drives a superposition of the $\sigma^\pm$ transitions). The $\pi$ transitions then only participate in the dynamics via spontaneous emission or other coupling processes such as gas collisions. We note, however, that this choice may be counter-intuitive, since it is opposite to the convention usually adopted in atomic physics in the weak magnetic field limit.
	
	\subsubsection{Vacuum decay}\label{sec:vacuum_decay}
	Decay into the electromagnetic vacuum is treated within the standard Born-Markov approximation, leading to a Lindbladian dissipator \cite{Lindblad1976,Breuer2002_BOOK}. The general form in our notation is
	\begin{align}
		\mathcal{D}_\mathrm{decay}[\rho] &= \sum_{dd' \in \mathrm{decays}} \Gamma_{dd'} \, \mathcal{L}[\rho; \sigma^+_d, \sigma^-_{d'}] \,, \label{eq::lindblad_decay_D}
	\end{align}
	where the Lindblad dissipator is defined as
	\begin{align}
		\mathcal{L}[\rho; \mathcal{O}_1, \mathcal{O}_2] &=\mathcal{O}_2 \rho \mathcal{O}_1 - \frac{1}{2}\mathcal{O}_1 \mathcal{O}_2 \rho - \frac{1}{2} \rho \mathcal{O}_1 \mathcal{O}_2 .
	\end{align}
	We note that this includes two conceptually separate processes. The diagonal terms ($d=d'$) corresponds to \textit{spontaneous emission}.
	
	The off-diagonal elements are \textit{cross-level decay terms} related to the effect of spontaneously generated coherences \cite{Ficek_Swain,Kiffner_Vacuum_Processes}. They are in principle directly analogous to spontaneous emission and a result of the same derivation treating the electromagnetic vacuum as a Markovian environment. The conceptual difficulty arises from their relation to the secular approximation within this derivation, which implies that the terms should only be counted if the involved levels' energy separation is much smaller than the linewidth. For much larger separations, the terms are neglected. If the separation is on the order of the linewidth, the secular approximation may break down and a Redfield equation \cite{Redfield1957,Breuer2002_BOOK} treatment may be necessary. We assume that the latter regime is not realized, which can be checked practically for sodium.
	
	The decay matrix $\Gamma_{dd'}$ is then defined via the dipole moments by
	\begin{align}
		\Gamma_{dd'} = \begin{cases}
			\frac{\omega_{0}\!^{3}}{3\pi\epsilon_0 \hbar c^3} \mathbf{d}^\dagger_d \mathbf{d}^{\mathstrut}_{d'} \qquad &\textrm{if } |\omega_d - \omega_{d'}| \ll \max(\Gamma_{d}, \Gamma_{d'})
			\\
			0 \qquad &\textrm{otherwise}
		\end{cases}\,,
	\end{align}
	where the single index is a shorthand $\Gamma_d = \Gamma_{dd}$ and the dipole moment is as defined earlier, with the subscript indicating the transition associated with the decay. For the diagonal elements, this definition is cyclic, since we defined the dipole moment via the reduced dipole moment in Eq.~\eqref{eq::dipole_moment_hyperfine}, which is in turn defined via the lifetime in Eq.~\eqref{eq:reduced_dp_moment_Def}.
	
	We further note that for sodium, the thermal modification of the vacuum decay rates is completely negligible at mesospheric temperatures, since the thermal occupation of the relevant excited states is tiny (below $10^{-22}$).
	
	\subsubsection{Multiple laser field driving}\label{sec:mult_laser_field_driving}
	In this section, we derive the centerpiece of the atomic dynamics --- how the bare levels of the atom interact with and are driven by multiple laser fields.
	
	\paragraph{Laser field Hamiltonian in the dipole approximation} --- We treat the laser field Hamiltonian in the electric dipole approximation \cite{CohenTannoudji1997,Steck2012_QONotes}. For an arbitrary number of laser fields and atomic transitions, it reads
	\begin{widetext}
		\begin{align}
			H_\mathrm{laser,int} &= - \sum_{l \in \textrm{laser fields}} \, \sum_{m \in \textrm{transitions}} (\mathbf{d}_m \sigma^+_m + \mathbf{d}^*_m \sigma^-_m) \cdot \mathbf{E}_l \cos(\tilde{\omega}_l t + \phi_l) \,, \label{eq:Hlaserint_def}
		\end{align}
	\end{widetext}
	where $\hat{\mathbf{d}}_m = \mathbf{d}_m \sigma^+_m + \mathbf{d}^*_m \sigma^-_m$ is the transition dipole operator, $\mathbf{d}_m$ the transition's dipole moment and $\sigma^+_m = \ket{e(m)}\bra{g(m)}$, with $g(m)$ [$e(m)$] the ground [excited] state of transition $m$. $\mathbf{E}_l$ is the real electric field amplitude of laser field $l$ and $\phi_l$ is a phase shift that we will below include into a complex version of the electric field.
	
	Note that already in setting up this Hamiltonian, standard approximations are involved. In particular, the electric field is treated semi-classically here. Hence, the master equation Eq.~\eqref{eq:master_def} is equivalent to the optical Bloch equations \cite{Haken1970,Allen1987_BOOK} from laser theory.
	
	\paragraph{Rotating wave approximation}
	One problem of the above formulation is that the Hamiltonian is explicitly time-dependent and the cosine dependence cannot easily be transformed away. In principle, the master equation can already be simulated, but fast time-scales require prohibitively fine grids on the time-axis.
	
	A further standard approximation that solves this issue is the \textit{rotating wave approximation}. It applies well to our scenario, since atoms only couple weakly to the electromagnetic field. The approximation may break down for strong coupling in cavities \cite{Irish2007}, long times \cite{FordOConnell1997}, and very strong fields \cite{BlochSiegert1940}, however, none of these conditions are realized in sodium LGSs.
	
	Within a multi-field generalization of this approximation, the Hamiltonian $H_\mathrm{laser} = H_0 + H_\mathrm{laser,int}$ can be transformed unitarily into
	\begin{align}
		H_\mathrm{drive} &\approx H_\mathrm{detuning} + H_\mathrm{drive,int} \,, \label{eq::H_rot_frame}
	\end{align}
	where
	\begin{align}
		H_\mathrm{detuning} &= - \sum_{n \in \mathrm{levels}} \Delta_n \ket{n}\bra{n} \,,
		\\
		H_\mathrm{drive,int} &= \sum_{l \in \textrm{laser drives}} \frac{\hbar}{2} (\Omega^*_{l} \sigma^+_l + \Omega_{l} \sigma^-_l ) \,. \label{eq::H_drive_int}
	\end{align}
	We have thereby eliminated the explicit time-dependence. Here, the laser ``drives'' are the laser fields split uniquely over the transitions they apply to and the ``drive'' subscript of the Hamiltonian refers to the unitarily transformed and approximated $H_\mathrm{laser}$. The derivation of this equation, the definition of Rabi frequencies, and the solution for the multi-field detunings $\Delta_n$ are provided in Appendix~\ref{app:rot_wave}.
	
	\subsubsection{Laser linewidth}\label{sec:laser_linewidth}
	In Sec.~\ref{sec:mult_laser_field_driving}, we derived the optical Bloch equations for multiple laser fields. Implicitly, we assumed all fields to be fully monochromatic. In practice, however, lasers have a finite linewidth. In the monochromatic LGS case, it has been shown to act as a saturation mitigation tool \cite{Holzloehner2010} --- spreading the intensity over different velocity classes or transitions reduces saturation --- and has been employed practically \cite{EnderleinLison2026,Holzloehner2016}.
	
	For this reason, it is important to include the laser linewidth in our formalism. If treated in full generality, this complicates matters rather heavily, since it leads to an explicit time-dependence in the equation. The time-dependence is in principle not a problem, but makes the problem computationally much more expensive. We can, however, include the linewidth without an additional time-dependence by employing a quantum statistical approach and standard approximations.
	
	The main assumption necessary for this approach is a \textit{Lorentzian laser line shape}. Practically, this may not always be the case, but Lorentzians usually provide a good approximation. For the Lorentzian case, we can translate the noise from the laser linewidth into a \textit{dephasing} term within the optical Bloch equations \cite{Walls2008,Carmichael1999,Carmichael2008} by employing quantum statistical methods (see Appendix~\ref{app:linewidth_deriv}), which reads
	\begin{align}\label{eq:linewidth_op}
		\mathcal{D}_\mathrm{linewidth}[\rho] &= - \sum_{n,m \in \mathrm{levels}} G_{nm} \big[\ket{n}\bra{n};\, \big[\ket{m}\bra{m};\, \rho\big]\big]  \,.
	\end{align}
	Here, $G_{nm}$ is a correlation matrix, which is defined in Appendix~\ref{app:linewidth_deriv}. Note that while this expression may seem to be independent of the laser fields, their properties enter through the $G$-matrix. E.g.~levels which have no laser fields connected to them will have zero $G$-matrix elements.
	
	Note that Eq.~\eqref{eq:linewidth_op} can in principle be expressed as a sum over Lindblad terms, which is, however, less convenient than the above form.
	
	Further note that the above linewidth model substantially differs from the heuristic linewidth model used in LGSBloch \cite{Holzloehner2010} already in the monochromatic case.
	
	\subsubsection{External magnetic fields}\label{sec:magnetic_fields}
	The magnetic field interaction is a Hamiltonian term given by
	\begin{align}
		H_B = -\boldsymbol{\upmu} \cdot \mathbf{B} \,,
	\end{align}
	where $\boldsymbol{\upmu}$ is the magnetic dipole operator of the atom and $\mathbf{B}$ is the external magnetic field.
	
	For practical use, we have to express $\boldsymbol{\upmu}$ in terms of the basis states, which is tedious mathematically, though conceptually simple, as shown in the following.
	
	First, the Hamiltonian is written out [see e.g.~Eq.~(18) in \cite{Steck_Sodium}] as
	\begin{align}
		H_B = \frac{\mu_B}{\hbar} (g_S \mathbf{S} + g_L \mathbf{L} - g_I \mathbf{I}) \cdot \mathbf{B} \,,
	\end{align}
	where $g_S$, $g_L$, and $g_I$ are the electron spin, electron orbital, and nuclear $g$-factors, respectively. Note that the sign convention here is such that all the $g$-factors are positive.
	
	Expanding $\mathbf{S}$, $\mathbf{L}$ and $\mathbf{I}$ in the hyperfine basis and writing out the dot product in the spherical basis allows us to reduce the magnetic field Hamiltonian to a matrix element expression, which reads
	\begin{align}
		H_B =&
		= \sum_{xy \in \mathrm{levels}} H^B_{xy} \ket{x} \bra{y} \nonumber \,,
	\end{align}
	where $x=\{n',L',J',I',F',m'_F\}$, $y=\{n,L,J,I,F,m_F\}$. The derivation of this expression and the matrix elements $H^B_{xy}$ are defined in Appendix~\ref{app:magnetic_field_Deriv}.
	
	\subsubsection{Full single stationary atom Liouvillian}
	Combining all processes, the full Liouvillian operator for a single stationary atom in our approach is then given by
	\begin{align}\label{eq:L_single_def}
		L_\mathrm{single} = L_\mathrm{drive} + L_\mathrm{decay} + L_\mathrm{linewidth} + L_B\,,
	\end{align}
	where the individual process Liouvillians are defined by
	\begin{align}
		L_\mathrm{drive} \, \rho &= \, -\frac{i}{\hbar} \big[ H_\mathrm{drive}; \rho \big] \,,
		\\
		L_\mathrm{decay} \, \rho &= \, \mathcal{D}_\mathrm{decay}[\rho] \,,
		\\
		L_\mathrm{linewidth} \, \rho &= \, \mathcal{D}_\mathrm{linewidth}[\rho] \,,
		\\
		L_B \, \rho &= \, -\frac{i}{\hbar} \big[ H_B; \rho \big] \,,
	\end{align}
	such that the optical Bloch equation can be written as
	\begin{align}
		\dot{\rho} = L_\mathrm{single} \, \rho \,.
	\end{align}

	\subsection{Velocity-ensemble \& Gas cloud physics}\label{sec:ensemble}
	In this section, we extend the formalism to include processes that go beyond the atomic state of an individual stationary atom by coupling to the velocity degree of freedom.
	
	Our treatment of these effects is again based on known techniques, which in this case have been introduced for gas cell \cite{Rochester2010_PhD} and monochromatic LGS \cite{Holzloehner2010} conditions. The purpose of this section is mainly to write out the underlying equations within our modular framework, which enables a seamless extension to the polychromatic case.
	
	\subsubsection{General setup}
	We first introduce the velocity degree of freedom by extending the single stationary atom density matrix $\rho$ to a longitudinal velocity ensemble $\rho(v)$. This object is a distribution of atomic states over the velocity along the laser direction $v$.
	
	Transversal velocities perpendicular to the laser direction are not tracked explicitly, though treated partially within an averaging approach (see Sec.~\ref{sec:transit}).
	
	We note that in principle, a full velocity ensemble would require an object that allows for coherences between different velocities, that is a density matrix of the form $\rho(v, v')$. This object, however, would be prohibitively large for a computational implementation (see also Sec.~\ref{sec:simulation}). As has already been done in the monochromatic case \cite{Holzloehner2010}, cross-velocity coherences are therefore neglected. That is, the density matrix is assumed to be diagonal in the velocity degree of freedom. This assumption mainly constitutes an approximation of the recoil effect, see Sec.~\ref{sec:recoil} below.
	
	\subsubsection{Doppler detuning}\label{ref:doppler}
	If the atoms are moving away from (positive velocities) or towards (negative velocities) the laser source, the laser frequency in the atomic rest-frame is shifted due to the Doppler effect, which modifies the detuning. For a laser field $l$, the non-relativistic Doppler shift shifts the frequency of the laser field such that
	\begin{align}
		\tilde{\Delta}_{l} \rightarrow \tilde{\Delta}^\mathrm{doppler}_{l}(\mathbf{v}) = \tilde{\Delta}_{l} - \mathbf{k}_{l} \cdot \mathbf{v} \,,
	\end{align}
	where $\mathbf{k}_l$ is the lasers wave vector and $\mathbf{v}$ is the atom velocity. Since we have the laser point in $z$-direction, we get
	\begin{align}
		\tilde{\Delta}^\mathrm{doppler}_{l}(v) = \tilde{\Delta}_{l} - v k^z_{l} \,,
	\end{align}
	where we use $v$ as a shorthand for $v_z$. Applying this to the derivation of Eq.~\eqref{eq::detuning_sol}, the laser frequency vector (see also Sec.~\ref{sec:mult_laser_field_driving}) is shifted such that
	\begin{align}
		\boldsymbol{\chi}^\mathrm{Doppler}_\mathrm{Bloch}(v) &= \boldsymbol{\omega} + \mathbf{A}^+ \, \left( \tilde{\boldsymbol{\omega}} - v \mathbf{k}_z - \mathbf{A}\,\boldsymbol{\omega}\right) \nonumber
		\\
		&= \boldsymbol{\chi}_\mathrm{Bloch} - v \mathbf{A}^+ \mathbf{k}_z \,.
	\end{align}
	 This modification is applied to the single atom Liouvillian $L_\mathrm{single}$ for each velocity block, such that $\Delta_n\rightarrow \Delta_n(v)$.
	
	\subsubsection{Light-induced recoil}\label{sec:recoil}
	An important process in both monochromatic and polychromatic LGSs is atomic recoil caused by the absorbed photons from the laser.
	
	On the level of the master equation, one can in principle straightforwardly model this process. We modify Eq.~\eqref{eq::H_drive_int}, which describes the process of photon absorption without recoil, to
	\begin{align}
		H_\mathrm{drive,int}^\mathrm{recoil} &= \sum_{l \in \textrm{laser drives}} \frac{\hbar}{2} (\Omega^*_{l} \sigma^+_l e^{+ik\hat{z}} + \Omega_{l} \sigma^-_l e^{-ik\hat{z}} ) \,. \label{eq::H_rot_frame_recoil}
	\end{align}
	States are now denoted as a tensor product $\ket{s}\otimes \ket{v}$ of the internal atomic state $\ket{s}$ and the velocity state $\ket{v}$. The exponential of the $\hat{z}$-operator --- where $\hat{z}$ is the position operator in the laser direction --- then causes the velocity of the state to be shifted, that is
	\begin{align}
		e^{\pm i k \hat{z}} \ket{s}\otimes \ket{v} = \ket{s}\otimes \ket{v \pm \frac{\hbar k}{m}} \,,
	\end{align}
	where $m$ is the mass of the atom. We can therefore write
	\begin{align}
		\sigma^\pm_l e^{\pm i k \hat{z}} = \sigma^\pm_l \int dv \, \ket{v \pm \frac{\hbar k}{m}}\bra{v} \,.
	\end{align}
	The Hamiltonian in Eq.~\eqref{eq::H_rot_frame_recoil} therefore causes coherences between different velocity state and therefore couples the diagonal of $\rho(v,v')$ to off-diagonal elements. Our reduction to $\rho(v)$ therefore fails for the recoil process.
	
	There is, however, a useful workaround for this issue in the form of a phenomenological approximation, which was introduced for monochromatic LGSs in \cite{Holzloehner2010,Rochester2010_PhD}. There, the recoil is associated with the \textit{spontaneous emission} of a photon --- that is the spontaneous decay of a state --- instead of the coherent absorption of a laser photon. For the monochromatic case, this model relies on the observation that the recoil $\Delta v_\mathrm{r}$ = 2.9461 cm/s (equivalent to a Doppler shift of 50.004 kHz) is much smaller than the velocity discretization step size $\Delta v$ necessary to sufficiently sample the Maxwell-Boltzmann distribution and emission line. Significant recoil is then only achieved by many driving cycles, which allows us to approximately swap absorption for emission. Since spontaneous emission is incoherent, it allows to express recoil as a process coupling different diagonal elements of $\rho(v,v')$ and can therefore be resolved within the $\rho(v)$ reduction.
	
	The approach has been extensively tested for monochromatic LGSs \cite{Holzloehner2010} and found to be in good agreement with experiment \cite{Holzloehner2016,Bustos2016,Hellemeier2022}. For polychromatic LGSs, the argument is a priori more involved. The reason is that for multi-laser excitation, the decay may happen on different paths than the excitation. That is, for example, in a multi-photon excitation the recoil of the first transition may only be accounted for after the second transition has occurred. While this objection is valid, in addition to the small recoil per scattered photon approximation, for the case of bi-chromatic 589~nm and 569~nm excitation of sodium at typical achievable intensities with current laser technology \cite{EnderleinLison2026}, the recoil is mainly caused by the 589~nm laser, since 569~nm excitation is much less efficient. The polychromatic excitation can therefore be seen as a small perturbation on top of the usual monochromatic driving and we can still utilize the above approximation.
	
	Mathematically, this formulation is achieved by discretizing the velocity axis into velocity groups. Light-induced recoil is described by causing a fraction $\frac{v_\mathrm{r}}{\Delta v}$ of the excited-state atoms in each velocity group to be transferred upon decay into the next higher velocity group. Here, $\Delta v$ is the width of a particular velocity group. The latter may vary along the velocity grid since uneven grids are favorable to capture the different scales of the energy span of the atomic states and the Maxwell-Boltzmann distribution.
	
	As a first term, we then require an adjustment of the single atom decay channel by introducing
		\begin{align}
			\mathcal{D}_\mathrm{recoil,1}[\rho(v_i)] = -\sum_{d \in \mathrm{decays}} \Gamma_{d,i}^\mathrm{recoil} \, \mathcal{L}[\rho(v_i); \sigma^+_d, \sigma^-_{d}] \label{eq::lindblad_recoil1}
		\end{align}
	where $\Gamma_{d,i}^\mathrm{recoil} = \frac{v_{\mathrm{r},d}}{\Delta v_i} \Gamma_d$,  $v_i$ are the velocity groups and $\Delta v_i$ is the corresponding bin width. This dissipator acts in addition to $\mathcal{D}_\mathrm{decay}$ from earlier and therefore simply adjusts the spontaneous decay rate slightly.
	
	This fraction, which is subtracted from the diagonal decay, then jumps to the next velocity class. This cross-velocity decay is associated with the jump operators
	\begin{align}
		J^{\mathrm{recoil}}_l = \sqrt{\Gamma^\mathrm{recoil}_{i,l}} \ket{g, v_{i+1}}\bra{e, v_i} =: \sqrt{\Gamma^\mathrm{recoil}_{i,l}} \sigma^-_{l,v_i\rightarrow v_{i+1}}\,,
		\\
		J{^{\mathrm{recoil}}_l}^\dagger = \sqrt{\Gamma^\mathrm{recoil}_{i,l}} \ket{e, v_i}\bra{g, v_{i+1}} =: \sqrt{\Gamma^\mathrm{recoil}_{i,l}} \sigma^+_{l,v_i\rightarrow v_{i+1}}\,.
	\end{align}
	Substituting into the Lindblad dissipator, similarly to Eq.~\eqref{eq::lindblad_decay_D} for spontaneous decay, we get
		\begin{align}
			\mathcal{D}_{\mathrm{recoil},2}[\rho(v_i)] &=  \sum_{d\in\mathrm{decays}} \Gamma^\mathrm{recoil}_{d,i} \mathcal{L}[\rho(v_i); \sigma^+_{d,v_i\rightarrow v_{i+1}}, \sigma^-_{d,v_i\rightarrow v_{i+1}}] \,.
		\end{align}
	The anti-commutator part of this dissipator is still entirely within the original velocity group's state block (since it is responsible for the disappearance of the excitation), while the recycling term is off-diagonal, mapping from $v_i$ to $v_{i+1}$. We can therefore simplify the sum of the two recoil terms to get
	\begin{widetext}
		\begin{align}
			\mathcal{D}_\mathrm{recoil}[\rho(v_i)] = \mathcal{D}_{\mathrm{recoil},1}[\rho(v_i)] + \mathcal{D}_{\mathrm{recoil},2}[\rho(v_i)] = \sum_{d\in\mathrm{decays}} \Gamma^\mathrm{recoil}_{d,i} \left( \sigma^-_{d,v_i\rightarrow v_{i+1}} \rho(v_i) \sigma^+_{d,v_i\rightarrow v_{i+1}} - \sigma^-_{d} \rho(v_i) \sigma^+_{d} \right) \,.
		\end{align}
	\end{widetext}
	It is therefore only the recycling term that is shifted to the velocity off-diagonal.

	\subsubsection{Atomic exchange effects}\label{sec:transit}
	Another important physical effect for the guide star is the transit of atoms through the beam in the mesosphere. That is, an atom that has been excited by the laser may leave the beam region before decaying or being further excited via the second color laser. Other atoms in the ground state enter the beam region. Transit has both detrimental and beneficial effects. Particularly in the monochromatic case, the replenishing of atoms can be useful due to mitigating population trapping in dark ground states, such as in the absence of a repumper. In the polychromatic case, however, the loss of atoms excited by the first color can reduce the excitation rate on the second transition.
	
	In the previous theory for monochromatic LGSs \cite{Holzloehner2010}, this effect is also included. Here, we model atomic entrance into and exit from the beam by 
	\begin{align}
		\tilde{\mathcal{D}}_\mathrm{ex}[{\rho(v)}] = -\gamma_\mathrm{ex} \, \rho(v) + \gamma_\mathrm{ex} \, \rho_\mathrm{dark}(v) \,,
	\end{align}
	where $\rho_\mathrm{dark}(v)$ is the state of the atoms returning from the dark region.
	
	Note that we have introduced a tilde-notation for this operator, since it does not fulfill the formal criteria of a dissipator. The term $\gamma_\mathrm{ex} \, \rho_\mathrm{dark}(v)$ is in fact not dependent on the ensemble state $\rho(v)$ at all and can therefore not be expressed as a linear operator acting on it. This term fundamentally changes the structure of the master equation [see also Sec.~\ref{sec::steady_state}].
	
	The latter is assumed to be the thermal state at the environment temperature. At the relevant temperatures, we have
	\begin{align}
		\Delta f_\mathrm{thermal} = \frac{k_\mathrm{B} T}{h} &= 4.10\,\mathrm{THz} \,,
	\end{align}
	which is much bigger than the energy spacing between the $F=1$ and $F=2$ ground states ($3S_{1/2}$) of sodium, but much smaller than the spacing to the next main level ($3P_{1/2}$ / $3P_{3/2}$). We can therefore assume the thermal equilibrium state $\rho_\mathrm{dark}$ to be a Maxwell-Boltzmann distribution over the ground state hyperfine levels. That is,
	\begin{align}
		\rho_\mathrm{dark}(v) = f(v) \rho_\mathrm{ground} \,,
	\end{align}
	where $\rho_\mathrm{ground}$ is a diagonal state equally distributed over the $3S_{1/2}$ levels, the one-dimensional Maxwell-Boltzmann distribution is
	\begin{align}
		f(v)=\frac{1}{\sqrt{\pi} v_\mathrm{D}} e^{-\frac{v^2}{v_\mathrm{D}^2}} \,,
	\end{align}
	and $v_\mathrm{D} = \sqrt{\frac{{2k_BT}}{m}}$ with $T$ the temperature in the mesosphere, $k_B$ the Boltzmann constant, and $m$ the atomic mass --- in our case of $^{23}\text{Na}$.
	
	Our theoretical approach, however, is fully generally and works for any $\rho_\mathrm{dark}(v)$, which can be provided as an input to the computational algorithm in Sec.~\ref{sec:simulation}.
	
	\subsubsection{Velocity-changing collisions}\label{sec:vccs}
	A physical process which is associated with the gas cloud in the mesosphere is the occurrence of velocity-changing collisions. The excited sodium atoms can collide with other atoms in the gas, causing the velocity to change. 
	
	A model for this process has again been developed for the monochromatic LGS case \cite{Holzloehner2010}, building on theory for gas cell experiments [see Eq.~(7.6) in \cite{Rochester2010_PhD}]. In our framework and for continuous velocity, we can write
	\begin{align}
		\mathcal{D}_\mathrm{vcc}[\rho(v)] = -\gamma_\mathrm{vcc} \rho(v) + \gamma_\mathrm{vcc} f(v) \int dv' \, \rho(v') \,.
	\end{align}
	There central assumption underlying this expression is the rapid thermalization of atoms. That is, it is assumed that any collision directly returns the atom to a Maxwell-Boltzmann distribution. Here, $\gamma_\mathrm{vcc}$ is the velocity-changing collision (vcc) rate. A typical value used in the literature is $\gamma_\mathrm{vcc} \approx (35\,\mathrm{\mu s})^{-1}$ \cite{Holzloehner2010}, which is based on theoretical estimation arguments.
	
	This can then be discretized to give
	\begin{align}
		\mathcal{D}_\mathrm{vcc}[\rho(v)] = -\gamma_\mathrm{vcc} \rho(v) + \gamma_\mathrm{vcc} f(v) \sum_{v'} \Delta v(v') \, \rho(v')  \,. \label{eq::vcc_discrete}
	\end{align}
	We note that compared to previous work, we use a different convention where $\rho(v)$ is the distribution over velocity, while \cite{Holzloehner2010,Rochester2010_PhD} define the state integrated over a velocity bin, effectively absorbing $\Delta v(v)$ into $\rho(v)$. 
	
	Note that for trace preservation of the density matrix --- that is conservation of probability --- in the discretized picture, it is important that the prefactor of the second term sums to unity over velocities. That is, we need
	\begin{align}
		\sum_v f(v)\Delta v(v) = 1 \,.
	\end{align}
	This consistency criterion can be achieved in multiple ways. We choose to simply normalize $f(v)$ at the bin locations such that the above condition is fulfilled. That is, we choose a constant $a$,
	\begin{align}
		f(v) \rightarrow \tilde{f}(v) := a f(v) \quad \textrm{such that} \quad \sum_v \tilde{f}(v)\Delta v(v) = 1 \,.
	\end{align}
	We then modify Eq.~\eqref{eq::vcc_discrete} to get a self-consistent discretized VCC-term, that is
	\begin{align}
		\mathcal{D}_\mathrm{vcc}[\rho(v)] = -\gamma_\mathrm{vcc} \rho(v) + \gamma_\mathrm{vcc} \tilde{f}(v) \sum_{v'} \Delta v(v') \, \rho(v')  \,. \label{eq::vcc_discrete_mod}
	\end{align}
	
	\subsection{Dynamical solution}
	In this section, we outline how the resulting master equation is solved and how the return flux of the LGS can be computed subsequently.
	
	\subsubsection{Full master equation}\label{eq:master_full}
	The full optical Bloch equations including the atomic dynamics and velocity ensemble effects can now be written as
	\begin{align}
		\dot{\rho}(v) = L_\mathrm{tot}(v,v') \, \rho(v') + \beta_\mathrm{in}(v) \,, \label{eq::master_full}
	\end{align}
	where $L_\mathrm{tot}$ is an operator that acts both on the atomic state and the velocity degree of freedom. Collecting the terms from all previous processes, it is given by
	\begin{align}
		L_\mathrm{tot} = L_\mathrm{single} + L_\mathrm{recoil} + L_\mathrm{ex} + L_\mathrm{vcc} \,,
	\end{align}
	where $L_\mathrm{single}$ is the single atom operator defined in Eq.~\eqref{eq:L_single_def}, which acts on each velocity block separately, and
	\begin{align}
		L_\mathrm{recoil}(v,v') \, \rho(v') &= \, \mathcal{D}_\mathrm{recoil}[\rho(v)] \,,
		\\
		L_\mathrm{ex}(v,v') \, \rho(v') &= \, {\mathcal{D}}_\mathrm{ex}[\rho(v)] \,,
		\\
		\beta_\mathrm{in}(v) &= \gamma_\mathrm{ex} \, \rho_\mathrm{dark}(v) \,,
		\\
		L_\mathrm{vcc}(v,v') \, \rho(v') &= \, \mathcal{D}_\mathrm{vcc}[\rho(v)] \,,
	\end{align}
	where ${\mathcal{D}}_\mathrm{ex}[\rho(v)] = \tilde{\mathcal{D}}_\mathrm{ex}[\rho(v)] - \beta_\mathrm{in}(v)$.
	
	\subsubsection{Steady-state}\label{sec::steady_state}
	Based on Eq.~\eqref{eq::master_full}, one can in principle take multiple routes to investigate the dynamics of the LGS. Under CW laser operation, which is the case for TOPTICA Project's platform \cite{EnderleinLison2026}, we find the steady-state $\rho_\mathrm{ss}(v)$ of the master equation. That is we are looking for solutions of
	\begin{align}
		0 &= L_\mathrm{tot}(v, v') \, \rho_\mathrm{ss}(v') + \beta_\mathrm{in}(v) \,. \label{eq::steady_state_sol}
	\end{align}
	With discretized velocity and since $L_\mathrm{tot}$ is a linear operator, this is a matrix problem that can straightforwardly be solved numerically.
	
	Note that in general, there may be multiple solutions. Typically, however, there are no dark states and $L_\mathrm{tot}$ is invertible if there is a unique steady-state. The solution can then also be expressed as
	\begin{align}
		\rho_\mathrm{ss}(v) &= [L_\mathrm{tot}(v',v)]^{-1} \, \beta_\mathrm{in}(v') \,. \label{eq::steady_state_sol_inverse}
	\end{align}
	In the computational approach presented in Sec.~\ref{sec:simulation}, we use Eq.~\eqref{eq::steady_state_sol} directly and Eq.~\eqref{eq::steady_state_sol_inverse} is only provided here for illustration purposes.
	
	\subsection{Return flux}\label{sec::return_flux}
	The return flux can then be computed from the dynamical solution, in our case the steady-state. In the following, we first outline a simple approach to provide intuition. We then derive the fluorescence operator which accounts for cross-level decay and coherence.
	
	\subsubsection{Simple approach}\label{sec::simple}
	A simple approach to calculating the return flux is to only account for the diagonal spontaneous emission and simply count the number of photons emitted via the population of the corresponding excited state.

	For a given state $\rho$ of a single atom and a single decay channel $d: \, e(d)\rightarrow g(d)$, the emitted photon rate per atom at angle $\theta$ [in units of photons/s/sr/atom] is \cite{Holzloehner2010}
	\begin{align}
		\psi_d(\theta) = \frac{g_{p(d)}(\theta)}{4\pi} \, \Gamma_d \,  \rho_{e(d),e(d)} \,,
	\end{align}
	where $g_{p(d)}(\theta)$ is the angular emission pattern factor for the polarization $p(d)$ of transition $d$. For E1 transitions, $g_p(\theta)$ only depends on the polar radiation angle $\theta$ --- that is the angle relative to the laser beam at which we are observing the return flux --- and whether the transition is circularly ($\sigma^\pm$) or linearly ($\pi$) polarized. For guide star applications, the case of backwards observation corresponding to $\theta=0$ is typically employed. The emission pattern factors then read \cite{Holzloehner2010}
	\begin{align}
		g_\pi(\theta) &= \frac{3}{2} \sin^2(\theta) \,,
		\\
		g_\pm(\theta) &= \frac{3}{4} \left[1 + \cos^2(\theta)\right] \,,
	\end{align}
	
	Since the hyperfine levels and also some of the fine levels (e.g.~$3^2$P$_{3/2}$ and $3^2$P$_{1/2}$; $4^2$P$_{3/2}$ and $4^2$P$_{1/2}$; or $4^2$D$_{5/2}$ and $4^2$D$_{3/2}$ for sodium) are very close in transition energy, detection setups usually cannot distinguish their emitted photons. If we are looking at a wavelength $\lambda$ and do not distinguish a deviation $\delta\lambda$ around it, the total return flux at in this wavelength range is
	\begin{align}
		\psi_{\lambda,\delta\lambda}(\theta) = \sum_{d \in \textrm{decays with }\lambda(l) \in [\lambda-\delta\lambda, \lambda+\delta\lambda]} \psi_d(\theta) \,.\label{eq::emission_simple}
	\end{align}
	The above approach is mathematically simple and provided here for intuition. However, it does not account for coherences between the excited state, which can particularly exist between Zeeman sublevels of a given state. In the following section, a more complete approach based on the fluorescence operator is presented.
	
	\subsubsection{Fluorescence operator}
	The main process which is not included in this simple approach is potential interference in the emission process, that is interference between photons emitted from different transitions.
	
	These processes can be included by expressing the return flux as
	\begin{align}
		\psi_{\lambda,\delta\lambda}(\Omega) = \mathrm{Tr}\left[ \rho \, \hat{F}_{\lambda,\delta\lambda} \right] \,,
	\end{align}
	with the fluorescence operator
	\begin{widetext}
		\begin{align}
			\hat{F}_{\lambda,\delta\lambda} = \sum_{d,d'\in \mathrm{decays}} \frac{\omega_d^{3/2}\omega_{d'}^{3/2}}{8 \pi^2 \hbar\epsilon_0 c^3}\left(\mathbf{d}^*_d \cdot P_\perp(\hat{\Omega}) \cdot {\mathbf{d}}_{d'}\right) \Theta_{\omega_d \in [\omega_\mathrm{min}, \omega_\mathrm{max}]} \,, \label{eq::fluor_op_main}
		\end{align}
	\end{widetext}
	which is derived in Appendix~\ref{app:fluorescence_op_derivation}. Here, $\Omega$ is the solid angle including the zenith angle $\theta$ and the azimuthal angle $\phi$ and $\omega_\mathrm{min}$ ($\omega_\mathrm{max}$) is the angular frequency corresponding to $\lambda-\delta\lambda$ ($\lambda+\delta\lambda$).
	
	\subsubsection{Velocity ensemble}
	With the fluorescence operator, the return flux for the velocity ensemble can be straightforwardly expressed as
	\begin{align}
		\psi_{\lambda,\delta\lambda}(\Omega) = \int dv \, \mathrm{Tr}\left[\rho(v)\, \hat{F} \right] \,,
	\end{align}
	where cross-velocity interference is excluded.
	
	\subsection{Light transport \& Geometric effects}\label{sec:light_transport}
	
	\subsubsection{Beam profile integration}\label{sec:beam_profile}
	The above formalism allows us to calculate the return flux for an atomic ensemble under specific conditions, e.g.~for fixed intensity. That is, $\psi_{\lambda,\delta\lambda}(\Omega)$ has units of photons/s/sr \textit{per atom}. To obtain the total return flux, we have to sum over all atoms in the beam, that is integrate over the laser profile illuminating the mesosphere.
	
	To this end, it is useful to write $\psi_{\lambda,\delta\lambda}(\Omega)$ explicitly as a functional of the laser intensities $\{I_{\mathrm{beam},c}(x, y, h)\}$ for color $c$, that is $\psi_{\lambda,\delta\lambda}(\Omega) = \psi_{\lambda,\delta\lambda}(\Omega)\left[\{I_{\mathrm{beam},c}(x, y, h)\}\right]$.
	
	The total return flux can then be written as
	\begin{widetext}
		\begin{align}
			\Psi_{\lambda,\delta\lambda}(\Omega) =  \int_{h_0}^{h_1} dh \, \int dx \int dy  \, \rho_{N,\mathrm{Na}}(h)  \, \psi_{\lambda,\delta\lambda}(\Omega)\big[\{I_{\mathrm{beam},c}(x, y, h)\}\big]  \,. \label{eq:beam_integral}
		\end{align}
	\end{widetext}
	Note that this equation assumes that propagation effects across the sodium layer are negligible, but can straightforwardly be modified to go beyond this approximation (see also Sec.~\ref{sec::atmospheric_prop}). Further note that $h_0$ and $h_1$ are the distance to the lower edge and upper edge of the mesosphere along the laser, which may be tilted with respect to zenith.
	
	\paragraph{Method of intensity characteristics}\label{sec:intensity_char}
	Since computing $\psi_{\lambda,\delta\lambda}(\Omega)$ is computationally expensive, the above integral can be difficult to compute. In particular if one is interested in geometric dependencies, such as spot size variation, direct evaluation of the integral is a bad strategy since $\psi_{\lambda,\delta\lambda}(\Omega)$ is evaluated many times for the same intensities.
	
	One can circumvent this issue by introducing the \textit{intensity characteristic}
	\begin{align}
		\tilde{\psi}_{\lambda,\delta\lambda}\left(\Omega, \{I_{c}\}\right) = \psi_{\lambda,\delta\lambda}(\Omega)\big[\{I_{c}\}\big] \,.
	\end{align}
	That is the return flux is pre-computed on an intensity grid for a fixed velocity ensemble configuration. Subsequently, integrals such as Eq.~\eqref{eq:beam_integral} can be computed by interpolating the intensity characteristic.
	
	Note that it is also possible that additional parameters (for example the exchange rate $\gamma_\mathrm{ex}$) are dependent on location (for example on the height $h$). In such cases, $\psi_{\lambda,\delta\lambda}(\Omega)$ becomes explicitly dependent on this parameter and the intensity characteristic has to be evaluated for each realization of this parameter.
	
	\paragraph{Simple Gaussian laser profile model}
	A priori,  $I_{\mathrm{beam}, c}(x, y, h)$ can be any set of laser profiles in the mesosphere and the formula accounts for effects such as non-alignment of the different excitation colors. In the following, we will employ a simple model for the laser beam profiles. The model is given by Gaussian transversal profiles with varying focus along the sodium column
	\begin{align}
		I_{\mathrm{beam}, c}(x, y, h) = \frac{2P_{\mathrm{meso}, c}}{\pi w_c^2(h)} e^{-2\frac{(x-x_{0,c})^2 + (y-y_{0,c})^2}{w_c(h)^2}} \,,
	\end{align}
	where $P_{\mathrm{meso}, c}$ is the total laser power of color $c$ in the mesosphere and $x_{0,c}$ [$y_{0,c}$] is the center of the Gauss beam in x-direction [y-direction]. For the beam width, we employ a simple linear model\footnote{Note that a full Gaussian beam model could also be employed here, requiring a different height-dependence of the beam width.} $w_c(h) = w_\mathrm{ap} + h \frac{w_{0,c} - w_\mathrm{ap}}{h_0}$, where $w_\mathrm{ap}$ is the beam width directly after the launch aperture and $w_{0,c}$ is the beam width at the lower edge of the mesosphere at height $h_0$, which is typically around 80-90$\,$km at zenith.
	
	Note that this beam distribution model ignores atmospheric seeing and the resulting speckle pattern in the mesosphere \cite{Holzloehner2008,Holzloehner2010} as well as realistic Gaussian beam propagation. Each of these effects can, however, be straightforwardly included in the approach of intensity characteristics if the atmospheric conditions and launch setup are known precisely.

	\subsubsection{Atmospheric propagation}\label{sec::atmospheric_prop}
	The intensity characteristic determines the return flux in the mesosphere and is also defined in terms of input intensities in the mesosphere. Atmospheric propagation effects are then added by (a) computing the beam profile in the mesosphere from the laser launch setup and atmospheric propagation --- in the case considered here from the simple Gaussian profile model --- and (b) propagating the emission back down to the reception telescope. (a) is relevant before evaluating Eq.~\eqref{eq:beam_integral}, (b) afterwards.
	
	Assuming that (a) has been solved to obtain the beam profile in the mesosphere, we use a simple model for (b) which only accounts for atmospheric transmission and the reception telescope. The effect of seeing on polychromatic guide star performance has been investigated in \cite{Schoeck2002}, but is not accounted for here for simplicity, since we focus on the atomic dynamics and the resulting order of magnitude of 330~nm emission. Seeing enters indirectly in our formalism since it influences the spot size in the mesosphere. Its associated speckle pattern is, however, neglected.
	
	The return flux on ground in units of photons/s/m$^2$ is then simply given by
	\begin{align}
		\Psi^\mathrm{ground}_{\lambda,\delta\lambda} = \frac{\Psi_{\lambda,\delta\lambda}(\Omega_\mathrm{rec}) }{h_0^2} \,,
	\end{align}
	where $\Omega_\mathrm{rec}$ is the direction of the receiver.

	\section{Simulation}\label{sec:simulation}
	
	\subsection{Matrix form of the master equation}
	In order to simulate the state dynamics encoded in the optical Bloch equations using matrix methods, we have to translate the operator expressions derived in Sec.~\ref{sec:theory} into matrix form by choosing a basis. To avoid symbolic algebra, this section derives a direct procedure to do so.
	
	\subsubsection{Basis for the density matrix}
	We choose an atomic level basis for the density matrix and keep the notation general. For a level scheme with levels $\{i\}$, the operators $\ket{i}\bra{j}$ form a basis, since they can be used to expand the density matrix as
	\begin{align}
		\rho = \sum_{i,j \in \textrm{levels}} \rho_{ij} \ket{i}\bra{j} \,,
	\end{align}
	where
	\begin{align}\label{eq::rho_matrix_indexing}
		\rho_{ij} = \bra{j} \rho \ket{i}
	\end{align}
	are their matrix elements.
	
	\subsubsection{Liouvillian matrix}
	Our goal is to express the optical Bloch equations in matrix form. That is, we want to resolve Eq.~\eqref{eq:master_def} in the above basis to get a matrix expression
	\begin{align}
		\dot{\rho}_{pq} = \sum_{i,j \in \textrm{levels}} L_{pq,ij} \rho_{ij} \,,
	\end{align}
	where we call $L_{pq,ij}$ a Liouvillian matrix.
	
	\paragraph{Liouvillian matrix for the Hamiltonian} --- For a Hamiltonian $H = \sum_{ij\in\mathrm{levels}} H_{ij} \ket{i}\bra{j}$, the operation $\dot{\rho} = -\frac{i}{\hbar} \big[H; \rho\big]$ can be expressed as
	\begin{align}
		L^\mathrm{H}_{pq,ij} &= -\frac{i}{\hbar} \bra{p}\left[H; \ket{i}\bra{j}\right]\ket{q} \nonumber
		\\
		&=-\frac{i}{\hbar} \big( H_{pi}\delta_{j,q} - H_{jq}\delta_{p,i} \big) \,,
	\end{align}
	where $\delta_{i,j}$ is the Kronecker delta.
	
	\paragraph{Liouvillian matrix for the Lindbladian} --- Similarly, for a Lindbladian $\mathcal{L}[\rho; \mathcal{O}, \mathcal{U}]$, one can show that
	\begin{align}
		L^\mathcal{L}_{pq,ij} &= \mathcal{U}_{pi} \mathcal{O}_{jq} - \frac{1}{2}\bra{p}\mathcal{O} \mathcal{U} \ket{i}\delta_{jq} - \frac{1}{2} \bra{j} \mathcal{O} \mathcal{U}\ket{q} \delta_{pi} \,.
	\end{align}
	For the special case where $\mathcal{O}=\sigma^+_d$ and $\mathcal{U}=\sigma^-_{d'}$, this simplifies to
	\begin{align}
		L^{\mathcal{L}[\rho; \sigma^+_d, \sigma^-_{d'}]}_{pq,ij} =& \, \delta_{p,g(d')}\delta_{e(d'),i}\delta_{j,e(d)}\delta_{g(d),q} \nonumber
		\\
		& - \frac{1}{2}\delta_{p,e(d)}\delta_{e(d'),i}\delta_{j,q} \delta_{g(d),g(d')} \nonumber
		\\
		& - \frac{1}{2} \delta_{p,i}\delta_{j,e(d)}\delta_{e(d'),q} \delta_{g(d),g(d')} \,.
	\end{align}
	
	\paragraph{Liouvillian matrix for dephasing} --- Similarly, for a double commutator term $\mathcal{D}_\mathrm{dc} = \big[\mathcal{O};\, \big[\mathcal{U};\, \rho\big]\big]$, one can show that
	\begin{align}
		L^\mathrm{dc}_{pq,ij} =& \bra{p}\mathcal{O}\mathcal{U}\ket{i}\delta_{jq} + \bra{j}\mathcal{U}\mathcal{O}\ket{q}\delta_{ip} \nonumber
		\\
		&- \mathcal{O}_{pi}\mathcal{U}_{jq} - \mathcal{U}_{pi}\mathcal{O}_{jq} \,.
	\end{align}
	For $\mathcal{O}=\ket{n}\bra{n}$ and $\mathcal{U}=\ket{m}\bra{m}$, this simplifies to
	\begin{align}
		L^{\mathrm{dephasing},nm}_{pq,ij} &= \delta_{pn}\delta_{nm}\delta_{mi}\delta_{jq} + \delta_{jm}\delta_{mn}\delta_{nq}\delta_{ip} \nonumber
		\\
		&- \delta_{pn}\delta_{in}\delta_{jm}\delta_{qm} - \delta_{pm}\delta_{im}\delta_{jn}\delta_{qn} \,,
	\end{align}
	such that
	\begin{align}
		\sum_{n,m} G_{nm} L^{\mathrm{deph},nm}_{pq,ij} &= -(G_{pq} + G_{qp}-G_{pp} - G_{qq})\delta_{pi}\delta_{jq} \,.
	\end{align}
	
	\subsubsection{Matrix expression for the master equation processes}
	With this language, we can now express each of the Liouvillian operators introduced in Sec.~\ref{eq:master_full} for the physical processes encoded in the master equation in matrix form.
	
	Note the exceptional status of the exchange process, where $L_\mathrm{ex}$ provides a Liouvillian operator, but $\beta_\mathrm{in}(v)$ is separated and easily vectorized by itself.
	
	A summary of the matrix form of each term is provide in the following. For the single atom processes, we have
	\begin{widetext}
		\begin{align}
			L^{\textrm{drive}}_{pq,ij} &= L^{\textrm{detuning}}_{pq,ij} + L^{\textrm{drive,int}}_{pq,ij} \label{eq::L_drive_matrix}
			\\
			L^{\textrm{detuning}}_{pq,ij}(v, v')
			&= i \sum_{n \in \textrm{levels}} \Delta_n(v) \left[\delta_{p,n}\delta_{i,n}\delta_{j,q} - \delta_{p,i}\delta_{q,n}\delta_{j,n} \right] \, \delta_{v,v'} \,,
			\\
			L^{\textrm{drive,int}}_{pq,ij}
			&= \frac{i}{2} \sum_{l\in \textrm{laser fields}} \left[ \Omega^*_l \left( \delta_{p,e(l)}\delta_{i,g(l)}\delta_{j,q} - \delta_{p,i}\delta_{j,e(l)}\delta_{q,g(l)}\right) + \Omega_l \left( \delta_{p,g(l)}\delta_{i,e(l)}\delta_{j,q} - \delta_{p,i}\delta_{j,g(l)}\delta_{q,e(l)} \right)\right] \,,
			\\
			L^{\textrm{decay}}_{pq,ij}
			&= \sum_{d\in \textrm{decays}} \Gamma_d \left(\delta_{p,g(d)}\delta_{e(d),i}\delta_{j,e(d)}\delta_{g(d),q} - \frac{1}{2}\delta_{p,e(d)}\delta_{e(d),i}\delta_{j,q} - \frac{1}{2} \delta_{p,i}\delta_{j,e(d)}\delta_{e(d),q} \right) \,,
			\\
			L_{pq,ij}^\mathrm{linewidth} &= \left(G_{pq} + G_{qp} - G_{pp} - G_{qq}\right) \delta_{pi} \delta_{jq} \,,
			\\
			L^{B}_{pq,ij} &= -i H^B_{pi}\delta_{jq} + i H^B_{jq}\delta_{pi} \,.
		\end{align}
		For discrete velocity bins, the ensemble processes can be expressed as
		\begin{align}
			L^\mathrm{recoil}_{pq,ij}(v,v') &= \sum_{d\in\mathrm{decays}} \Gamma^\mathrm{recoil}_{d}(v') \, \delta_{p,g(d)}\delta_{i,e(d)}\delta_{j,e(d)}\delta_{q,g(d)} \, \left( \delta_{v,v'_{+1}} - \delta_{v,v'} \right) \,,
			\\
			L^\mathrm{ex}_{pq,ij}(v,v') &=  -\gamma_\mathrm{ex} \, \rho_{pq}(v) \delta_{ij} \delta_{v,v'} \,,
			\\
			\beta^\mathrm{in}_{pq}(v) &= \gamma_\mathrm{ex} \, \rho^\mathrm{dark}_{pq}(v) \,,
			\\
			L^\mathrm{vcc}_{pq,ij}(v,v') &= -\gamma_\mathrm{vcc} \rho_{pq}(v) \delta_{ij} \delta_{v,v'} + \gamma_\mathrm{vcc} \tilde{f}(v) \sum_{v'} \Delta v(v') \, \rho_{pq}(v') \delta_{ij} \,, \label{eq::L_recoil_matrix}
		\end{align}
	\end{widetext}
	where $v'_{+1}$ is the velocity bin shifted by one from $v'$.
	
	\subsubsection{Basis for superspace}
	In order to express the optical Bloch equations in a form compatible with matrix algebra (see Sec.~\ref{sec::steady_state}), we would like to turn the matrix indexing in Eqs.~\eqref{eq::L_drive_matrix}-\eqref{eq::L_recoil_matrix} into a vector representation. That is we want to flatten the density matrix by stacking it into a vector with a single index $\rho_\mu$. Such a construction is also called superspace in the context of density matrices.
	
	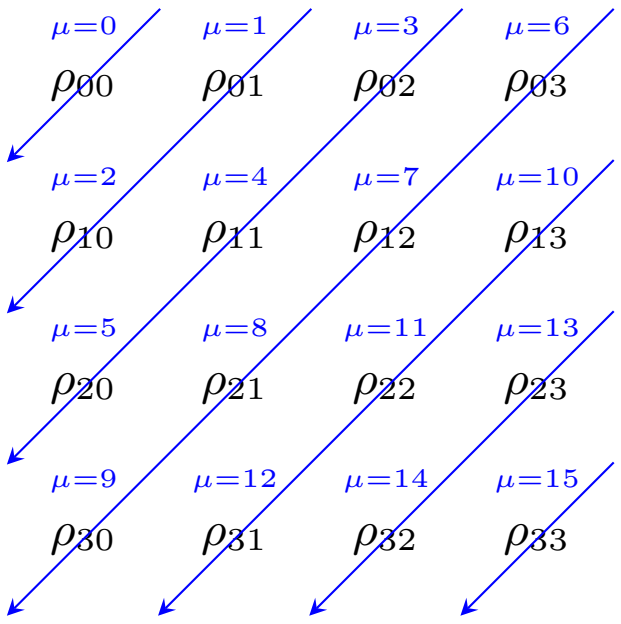
\begin{figure}[ht]
		\centering
		\begin{tikzpicture}[>=stealth, every node/.style={minimum size=1cm, anchor=center}]
			\node (A00) at (0, 0) {$\rho_{00}$};
			\node (A01) at (1, 0) {$\rho_{01}$};
			\node (A02) at (2, 0) {$\rho_{02}$};
			\node (A03) at (3, 0) {$\rho_{03}$};
			
			\node (A10) at (0, -1) {$\rho_{10}$};
			\node (A11) at (1, -1) {$\rho_{11}$};
			\node (A12) at (2, -1) {$\rho_{12}$};
			\node (A13) at (3, -1) {$\rho_{13}$};
			
			\node (A20) at (0, -2) {$\rho_{20}$};
			\node (A21) at (1, -2) {$\rho_{21}$};
			\node (A22) at (2, -2) {$\rho_{22}$};
			\node (A23) at (3, -2) {$\rho_{23}$};
			
			\node (A30) at (0, -3) {$\rho_{30}$};
			\node (A31) at (1, -3) {$\rho_{31}$};
			\node (A32) at (2, -3) {$\rho_{32}$};
			\node (A33) at (3, -3) {$\rho_{33}$};
			
			\draw[->, blue] (A00.north east) -- (A00.south west);
			\draw[->, blue] (A01.north east) -- (A10.south west);
			\draw[->, blue] (A02.north east) -- (A20.south west);
			\draw[->, blue] (A03.north east) -- (A30.south west);
			\draw[->, blue] (A13.north east) -- (A31.south west);
			\draw[->, blue] (A23.north east) -- (A32.south west);
			\draw[->, blue] (A33.north east) -- (A33.south west);
			
			\node[above=-18pt of A00, blue] {\tiny $\mu$=0};
			\node[above=-18pt of A01, blue] {\tiny $\mu$=1};
			\node[above=-18pt of A10, blue] {\tiny $\mu$=2};
			\node[above=-18pt of A02, blue] {\tiny $\mu$=3};
			\node[above=-18pt of A11, blue] {\tiny $\mu$=4};
			\node[above=-18pt of A20, blue] {\tiny $\mu$=5};
			\node[above=-18pt of A03, blue] {\tiny $\mu$=6};
			\node[above=-18pt of A12, blue] {\tiny $\mu$=7};
			\node[above=-18pt of A21, blue] {\tiny $\mu$=8};
			\node[above=-18pt of A30, blue] {\tiny $\mu$=9};
			\node[above=-18pt of A13, blue] {\tiny $\mu$=10};
			\node[above=-18pt of A22, blue] {\tiny $\mu$=11};
			\node[above=-18pt of A31, blue] {\tiny $\mu$=12};
			\node[above=-18pt of A23, blue] {\tiny $\mu$=13};
			\node[above=-18pt of A32, blue] {\tiny $\mu$=14};
			\node[above=-18pt of A33, blue] {\tiny $\mu$=15};
			
		\end{tikzpicture}
		\caption{Superspace vectorization for the example of a 4-level density matrix.}
		\label{fig:superspace_vectorization_illustration}
	\end{figure}
	
	We choose the vectorization depicted in Fig.~\ref{fig:superspace_vectorization_illustration}. As a formula, we can also determine a superspace index $\mu$ from density matrix indices $i,j$ by
	\begin{widetext}
		\begin{align}
			\mu(i,j) = \begin{cases}
				\frac{k(k+1)}{2} + i       & \text{if } k < N \\
				\frac{N(N+1)}{2} + (i-k+n-1) + \sum_{k_s=n}^{k-1}  [n-(k_s - (n-1))]     & \text{if } k \geq N
			\end{cases} \,,
		\end{align}
	\end{widetext}
	where $k=i+j$ is the diagonal number. An inverse $i(\mu)$, $j(\mu)$ can also be obtained, but an explicit form is omitted here for brevity.
	
	\subsection{Liouvillian primitives}
	The computational problem then consists of two time- and memory-intensive steps: 1. The creation of the Liouvillian superspace matrix $L_{\mu\nu}$ and 2. its inversion or solution of the steady-state equation Eq.~\eqref{eq::steady_state_sol}.
	
	For a single steady-state, step 1 indeed dominates the runtime by a large margin, making scans over parameters runtime intensive. For this reason, we introduce the concept of Liouvillian primitives for each process. It is based on the observation that most process Liouvillians in Eqs.~\eqref{eq::L_drive_matrix}-\eqref{eq::L_recoil_matrix} are linear in the involved parameters. For example, the laser drive interaction Liouvillian can be rewritten as
	\begin{align}
		L^{\textrm{drive,int}}_{pq,ij}
		&= \sum_{l\in \textrm{laser fields}} \left[ \Omega^*_l \tilde{L}^{\textrm{drive,int},(1)}_{l,pq,ij} + \Omega_l \tilde{L}^{\textrm{drive,int},(2)}_{l,pq,ij} \right]
	\end{align}
	where the Liouvillian primitives are
	\begin{align}
		\tilde{L}^{\textrm{drive,int},(1)}_{l,pq,ij} &= \frac{i}{2} \delta_{p,e(l)}\delta_{i,g(l)}\delta_{j,q} - \delta_{p,i}\delta_{j,e(l)}\delta_{q,g(l)} \,,
		\\
		\tilde{L}^{\textrm{drive,int},(2)}_{l,pq,ij} &= \frac{i}{2} \delta_{p,g(l)}\delta_{i,e(l)}\delta_{j,q} - \delta_{p,i}\delta_{j,g(l)}\delta_{q,e(l)} \,.
	\end{align}
	For a scan over different intensities, it is then much more efficient to precompute and store the Liouvillian primitives. This procedure is adopted for all processes, where applicable.
	
	\section{Benchmark}\label{sec:benchmark}
	\begin{figure}[ht]
		\centering
		\includegraphics[width=0.95\columnwidth]{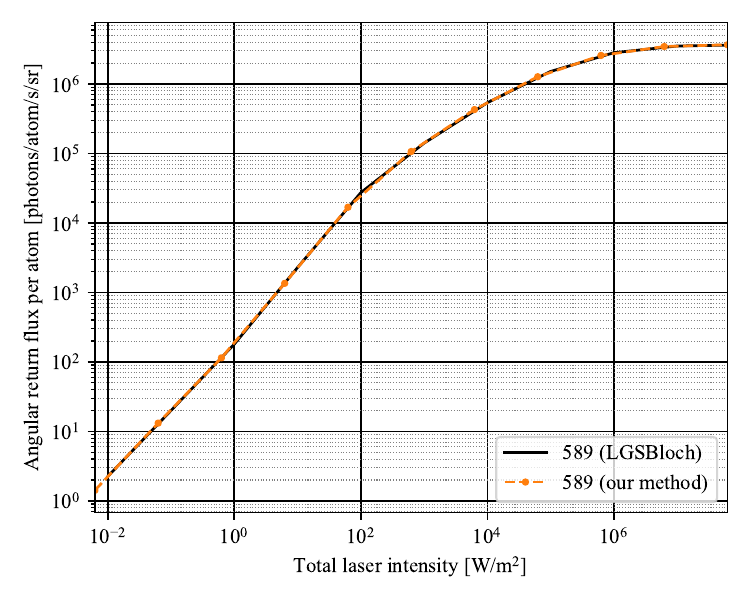}
		\caption{Benchmark of our method and simulation code in the monochromatic LGS case. The monochromatic intensity characteristic is shown, that is the angular return flux per atom in the mesosphere against total laser intensity (pump + repump at a repumper fraction $q_\mathrm{y}=0.15$). For comparison, we use the Mathematica package LGSBloch \cite{Rochester_ADM}, which is well-established for monochromatic LGS and has been tested experimentally \cite{Holzloehner2016,Bustos2016,Hellemeier2022}. Our method (yelllow dashed line, see legend) agrees well with the benchmark (solid black line). The parameters used for this plot are tabulated in Table~\ref{tab:parameters_poly_NEW} and are motivated by conditions at {Paranal observatory at zenith}.}
		\label{fig::benchmark}
	\end{figure}
	
	The theory of the monochromatic LGS has been developed for more than a decade \cite{Milonni1998,Milonni1999,Holzloehner2010}. The state-of-the-art model has already been developed 16 years ago \cite{Holzloehner2010} and is well tested experimentally \cite{Holzloehner2016,Bustos2016,Hellemeier2022}. The Mathematica software package LGSBloch \cite{Rochester_ADM} further implements this model numerically.
	
	The modular structure of our theory approach and computational framework imply that we can switch seamlessly between monochromatic and polychromatic LGS simulations. We can therefore view the monochromatic LGS as a limiting case and utilize it for benchmarking.
	
	Fig.~\ref{fig::benchmark} shows a comparison of the intensity characteristic for the monochromatic LGS, finding excellent agreement between our method and LGSBloch.
	{The parameters used for this plot are tabulated in Table~\ref{tab:parameters_poly_NEW} and are motivated by the magnetic field configuration at zenith at Paranal  observatory \cite{Holzloehner2010}, and TOPTICA Project's laser platform \cite{EnderleinLison2026}, which was used in the experiment.}
	
	\section{Results}\label{sec::results}
	
	In this section, we investigate the polychromatic guide star setup described in Sec.~\ref{sec::setup} with the goal to understand the order of magnitude of the polychromatic return flux --- particularly at 330~nm. We show that the spot size in the mesosphere plays a particularly crucial role.
	
	\subsection{Intensity characteristic}\label{sec::intensity_characteristic}
	
	\begin{figure}[ht]
		\centering
		\includegraphics[width=0.95\columnwidth]{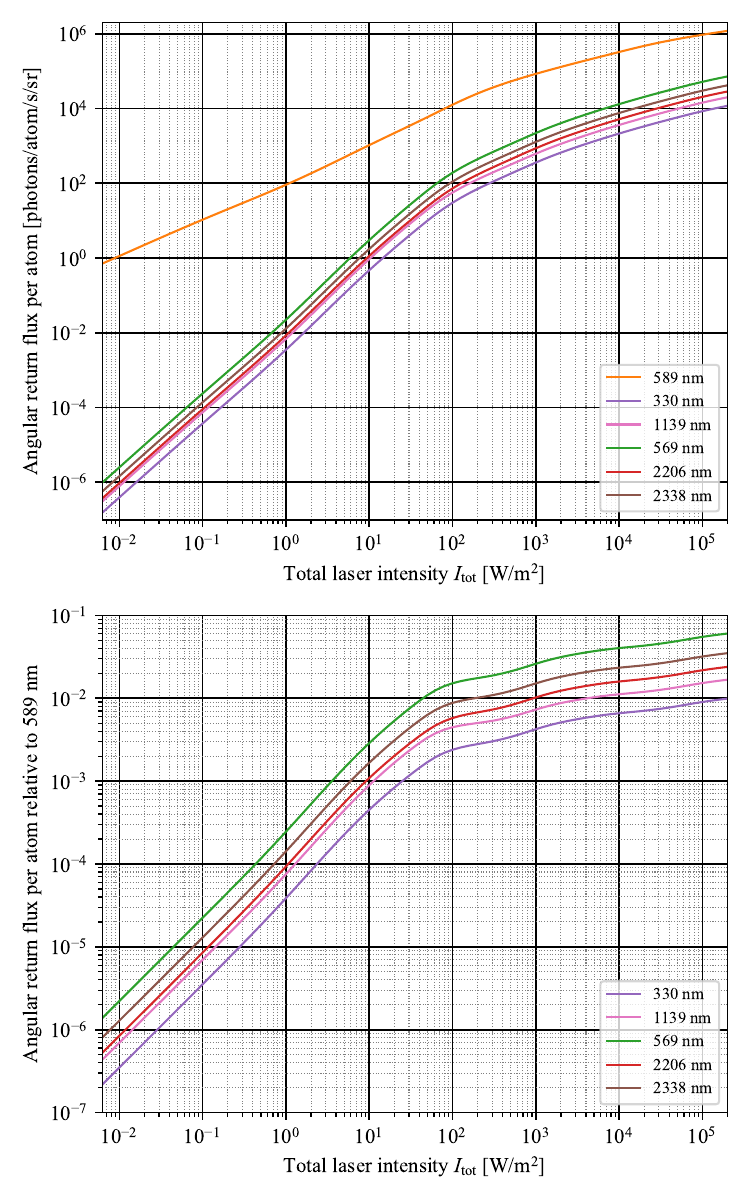}
		\caption{Top: Intensity characteristic --- that is the angular return flux per atom vs laser intensity (see Sec.~\ref{sec:intensity_char}) --- for the polychromatic LGS based on excitation with a 589 nm (yellow) and a 569 nm (green) laser. The return flux at different colors (see legend; note that the 1139$\,$nm line combines emissions from 1138$\,$nm to 1140$\,$nm, see also Fig.~\ref{fig::level_scheme_polychromatic}) is shown for the case of locked on-center and equally sized laser spots in the mesosphere at a power ratio of $I_\mathrm{589 nm}/I_\mathrm{569 nm}$ = 50/50, leading to a one-dimensional intensity characteristic for each return wavelength. Other parameters used are given in Table~\ref{tab:parameters_poly_NEW}. Bottom: Corresponding return flux relative to the  589~nm (yellow) return flux, that is the ratio $\tilde{\psi}_{\lambda}\left(\Omega, \{I_{c}\}\right)/\tilde{\psi}_\mathrm{589nm}\left(\Omega, \{I_{c}\}\right)$.}
		\label{fig::intensity_characteristic}
	\end{figure}
	
	First, we investigate the intensity characteristic, which according to Eq.~\eqref{eq:beam_integral} is the basis for further calculations including spot averaging. It therefore contains central information determining the polychromatic guide star behavior.
	
	We consider the simplest possible case, where the two laser beams at 589~nm and 569~nm are geometrically identical, that is they are coaxial, equally sized and identically collimated (equally sized along the whole sodium column). In that case, the intensity ratio is locked across the whole beam profile, such that we do not need to compute all intensity combinations. The intensity characteristic is then one-dimensional for this particular geometry. We consider the case of $I_\mathrm{589 nm}/I_\mathrm{569 nm}$=50/50, motivated by conditions in \cite{EnderleinLison2026}.
	
	Fig.~\ref{fig::intensity_characteristic} shows the resulting intensity characteristics for the different return colors. Note that at low intensities, the 589~nm (yellow) return flux scales approximately \textit{linearly} with intensity, until saturation effects become relevant, while the other colors only accessible via the polychromatic excitation scale \textit{quadratically}. This feature arises since the latter depend on both laser intensities, which are locked in this geometry, and has important implications for the spot size dependence. If intensities are in this low regime, the quadratic scaling makes it crucial to realize \textit{sufficiently small} spots in the mesosphere (see also the following Sec.~\ref{sec::spot_size} for a detailed discussion of spot size).
	
	At larger intensities, atomic saturation effects start to become relevant. The ratio of the polychromatic colors to 589~nm no longer scales linearly in this regime, but levels off gradually. Note that due to the thermal distribution in the mesosphere, which results in off-resonant driving for many atoms, this effect kicks in much later \cite{Holzloehner2010} than expected from naive single-atom saturation theory as is well-known in the atomic physics literature \cite{Steck2012_QONotes,Steck_Sodium}. Geometric effects, in particular the large regions of much lower intensity than the peak in Gaussian beam profile \cite{Daily1978}, further enhance this effect (see also the discussion in Sec.~\ref{sec::spot_size}).
	
	Note also that the intensity characteristic in Fig.~\ref{fig::intensity_characteristic} is calculated for a fixed repumper fraction. The optical ground-state pumping resulting from the repumper causes a small ``bump'' in the intensity characteristic (e.g.~for the yellow return flux, a rise above the initial linear scaling at low intensities, apparent at around $10^{-1}-10^{0}\,$W/m$^2$ in this case). The location of this feature is dependent on the repumper fraction and has to be optimized depending on which intensities are realized in the beam profile. Note that it is not useful to optimize to the peak intensity, since it only contributes little to the return flux \cite{Daily1978,Holzloehner2010}. Instead, a concrete beam profile should be considered. E.g.~for the polychromatic LGS, we are most interested in the 330~nm return flux, but one cannot infer achievable return flux ratios directly from its intensity characteristic due to the beam profile realizing a set of different intensities. Realistic calculations including the beam profile are provided in the following section.
	
	\subsection{Spot size \& power dependence}\label{sec::spot_size}

	\begin{figure*}[ht]
		\centering
		\includegraphics[width=0.95\textwidth]{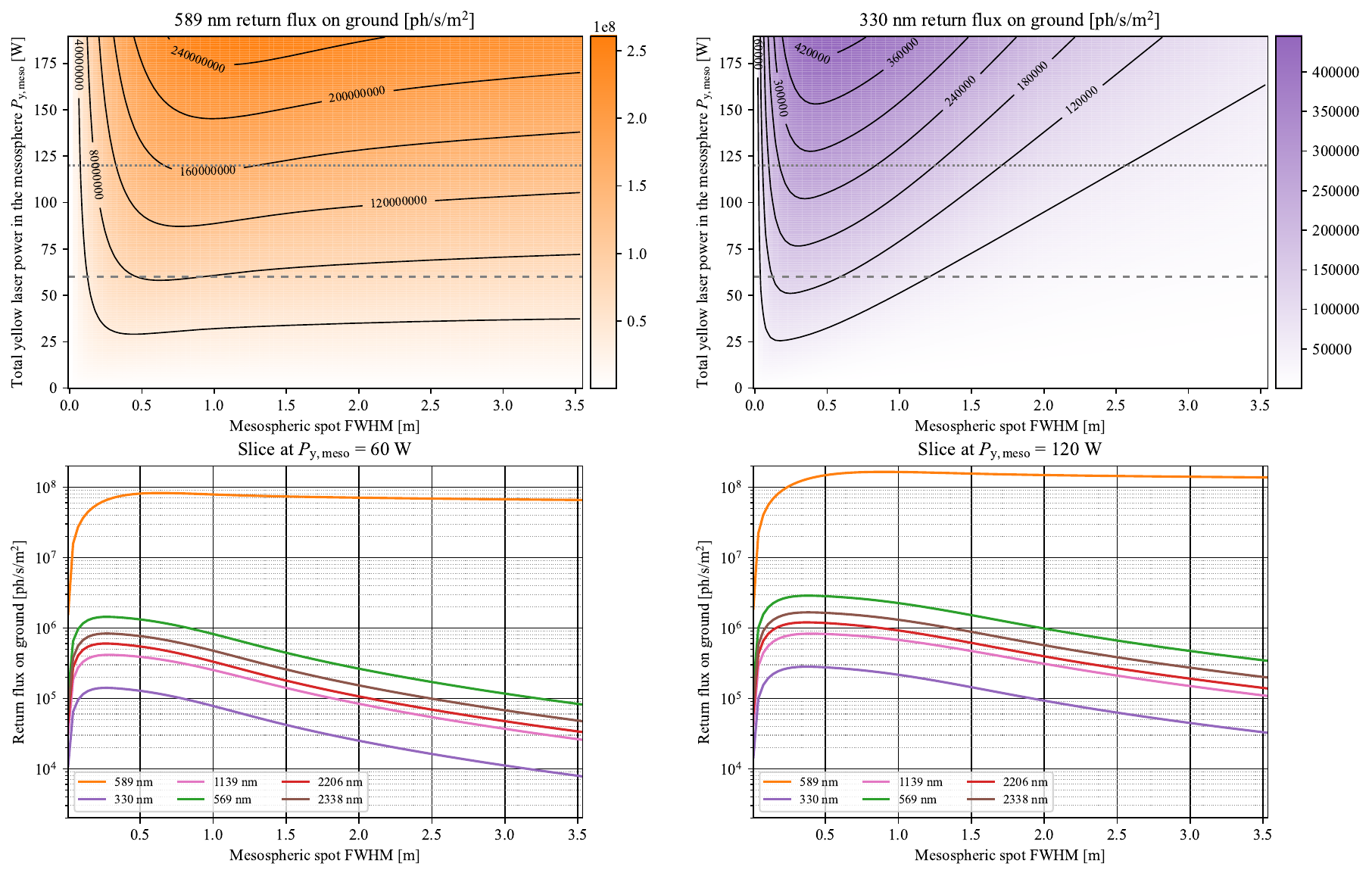}
		\caption{Spot size and power dependence of the polychromatic return flux. \textbf{Top left:} Return flux at 589~nm, the color of the standard monochromatic LGS, as a function of spot size in the mesosphere and total yellow laser power ($q_\mathrm{green}=0.5$). Larger spots are generally favorable here due to saturation effects. for intermediate laser intensities, however, there is a maximum with the spot size due to optical ground state pumping from the repumper, since a fixed repumper fraction of $q=0.15$ was considered here. \textbf{Top right:} Corresponding return flux at 330~nm. Due to the quadratic scaling at low intensities (see Sec.~\ref{sec::intensity_characteristic}), there is a pronounced maximum in the return flux with spot size variation for all powers shown. The maximum moves to larger spots as power is increased. The available power therefore determines if uplink precompensation will be necessary to achieve sufficient return flux for tip/tilt correction. \textbf{Bottom left/right:} Spot size dependence of the return flux at $P_\mathrm{y,meso}=$ 60 W / 120 W, respectively, corresponding to slices at the gray dashed / dotted line, respectively, in the 2D plots. The dependence for other polychromatic return colors is also shown (see legend). The plot shows that larger available powers may drastically lower the spot size requirements of the pLGS. Other parameters used in the simulation are tabulated in Table~\ref{tab:parameters_poly_NEW} and Table~\ref{tab:transmission_at89km_NEW}. Note that the 1139$\,$nm line combines emissions from 1138$\,$nm to 1140$\,$nm (see Fig.~\ref{fig::level_scheme_polychromatic}).}
		\label{fig::spot_size_power}
	\end{figure*}
	
	We now include the integration over the Gaussian beam profile in the mesosphere (see Sec.~\ref{sec:light_transport}) and compute the return flux on ground. Fig.~\ref{fig::spot_size_power} shows the result as a function of the spot size in the mesosphere and the yellow laser power in the mesosphere $P_\mathrm{y,meso}$. Both quantities are limited in practice --- the former by atmospheric seeing and the launch optics, the latter by the available laser technology and the atmospheric transmission --- such that the return flux dependence on these quantities is central for the design of a polychromatic LGS.
	
	For the 589~nm return flux (top left panel of Fig.~\ref{fig::spot_size_power}), we recover the behavior known from the monochromatic LGS \cite{Holzloehner2010}. For very small spots, saturation effects substantially reduce the return flux. At large spot sizes, the return flux approaches a constant value, since in the linear low-intensity regime of the intensity characteristic (see Fig.~\ref{fig::intensity_characteristic}),  the return flux is approximately proportional to the laser power, such that different spot sizes only redistribute the return intensity. At intermediate intensities, the optical ground-state pumping by the repumper leads to a weak maximum in the spot size dependence, since the repumper fraction $q_\mathrm{y}$ is kept fixed here (cf.~the ``bump'' in the intensity characteristic discussed in Sec.~\ref{sec::intensity_characteristic}). To achieve optimal conditions, the repumper fraction can be optimized for every parameter set separately.
	
	The 330~nm return flux (top right panel of Fig.~\ref{fig::spot_size_power}) behaves qualitatively differently. Due to its quadratic scaling at low intensities, spreading a fixed power over a larger area reduces the return flux, while for very small spots, saturation limits the return as in the yellow case. As a result, there is a pronounced optimal spot size for all powers shown. At $P_\mathrm{y,meso}=60$~W, the optimum lies at a spot size of approximately $0.2$~m FWHM, where the 330~nm return flux on ground is on the order of $10^5$~ph/s/m$^2$ --- about three orders of magnitude below the 589~nm return flux at the same power. With increasing power, the optimum moves to larger spots (approximately $0.4$~m FWHM at $P_\mathrm{y,meso}=120$~W) and the maximal 330~nm return flux approximately doubles. The optimal 330~nm return flux therefore scales much weaker than quadratically with power, since the optimal spot size grows such that the intensities across the beam profile remain close to the onset of saturation.
	
	The other polychromatic return colors (bottom panels of Fig.~\ref{fig::spot_size_power}) originate from the same two-photon excitation of the 4D$_{5/2}$ level (see Fig.~\ref{fig::level_scheme_polychromatic}) and therefore show the same qualitative behavior, with optimal spot sizes close to the one for 330~nm. Among the colors shown, the 330~nm return is the weakest, about one order of magnitude below the 569~nm return.
	
	These results have two practical implications. First, the optimal spot sizes at moderate powers are comparable to or smaller than the seeing-limited spot sizes typically realized without uplink precompensation. For reference, an angular size of 1~arcsec corresponds to approximately $0.44$~m at a distance of 90~km. Whether uplink precompensation is necessary to achieve sufficient 330~nm return flux for tip/tilt sensing \cite{Schoeck2002} therefore depends on the available laser power. Second, the decrease of the 330~nm return flux towards large spots becomes considerably less pronounced as the power is increased (compare the slices at 60~W and 120~W in the bottom panels of Fig.~\ref{fig::spot_size_power}). At $P_\mathrm{y,meso}=120$~W, for example, the 330~nm return flux at a spot size of 1~m FWHM already exceeds the maximal 330~nm return flux achievable at 60~W. Higher laser power therefore drastically relaxes the spot size requirements of the polychromatic LGS. Note, however, that in the context of tip/tilt sensing, the spot size does not only influence the return flux, but small spots are separately beneficial for centroiding precision, such that small spots are significantly favored \cite{EnderleinLison2026}.
	
	\subsection{Other parameter dependencies}
	
	\subsubsection{Power ratio}
	
	\begin{figure}[ht]
		\centering
		\includegraphics[width=0.95\columnwidth]{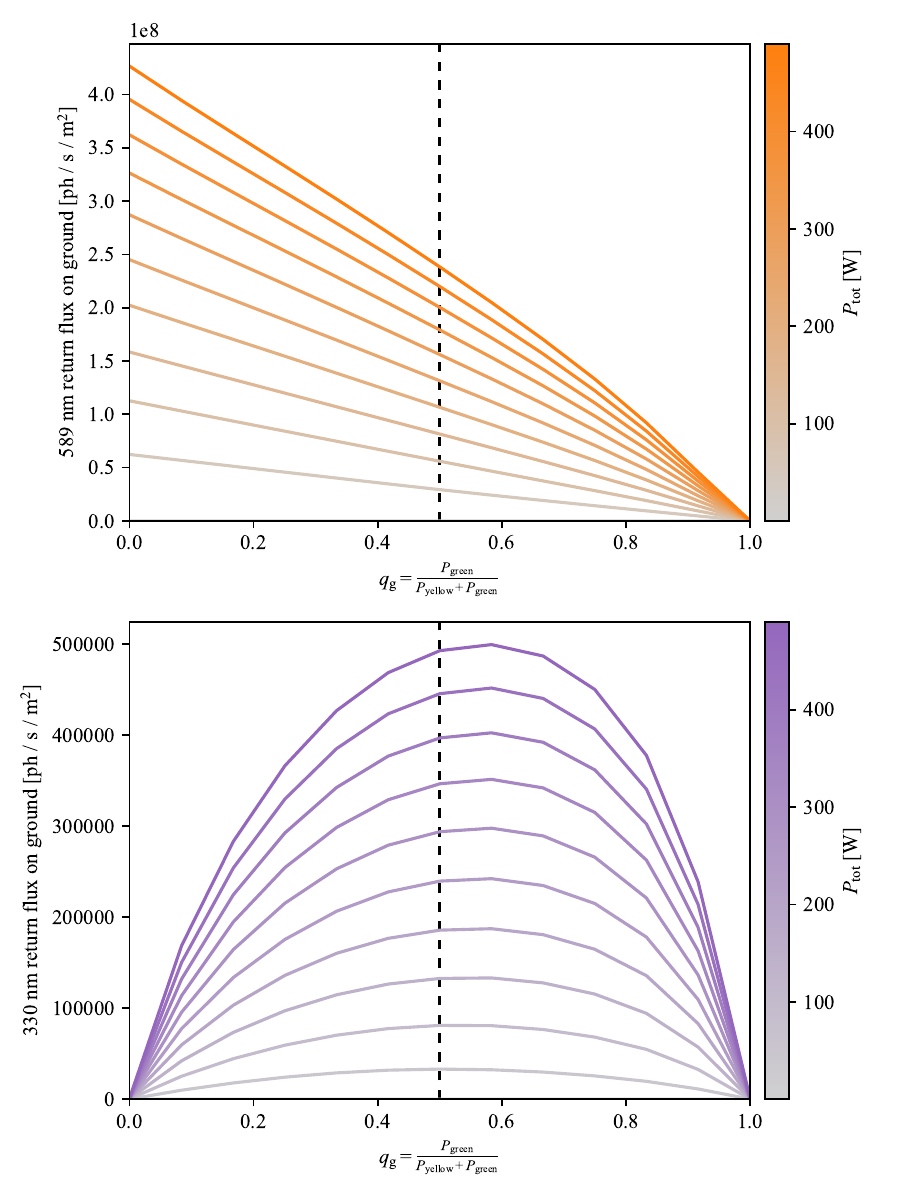}
		\caption{Return flux dependence on the green laser power ratio for different fixed total powers of $P_\mathrm{tot}=P_\mathrm{yellow}+P_\mathrm{green}$ (see colorbar) for a spot size of $0.58$\,m FWHM. \textbf{Top:} 589~nm return flux. The yellow return steadily decreases since the yellow laser power is gradually reduced to zero. \textbf{Bottom:} 330~nm return flux. Note that for each $q_\mathrm{g}$, the repumper fraction $q_\mathrm{y}$ was optimized. There is a maximum close to $q_\mathrm{g}=50\%$, but slightly shifted to more green intensity. The precise location of the maximum depends on the chosen parameters (see Table~\ref{tab:parameters_poly_NEW} and Table~\ref{tab:transmission_at89km_NEW} for further details). From a technological perspective, additional power in either laser is always beneficial, such that this optimization is only relevant if the launch optics limit the total power.} 
		\label{fig::power_ratio}
	\end{figure}
	
	Next, we investigate how a fixed total power $P_\mathrm{tot}=P_\mathrm{yellow}+P_\mathrm{green}$ is best distributed between the two lasers, which is characterized by the green power ratio $q_\mathrm{g}$ (see Sec.~\ref{sec::setup}). Fig.~\ref{fig::power_ratio} shows the corresponding return flux, where the repumper fraction $q_\mathrm{y}$ was optimized for each $q_\mathrm{g}$.
	
	The 589~nm return flux decreases monotonically with $q_\mathrm{g}$, following the decreasing yellow power, and vanishes at $q_\mathrm{g}=1$. The 330~nm return flux, in contrast, vanishes in both limits $q_\mathrm{g}=0$ and $q_\mathrm{g}=1$, since the two-photon excitation of the 4D$_{5/2}$ level requires both lasers. In the low-intensity regime and ignoring optical pumping nonlinearities, where the 330~nm return flux scales roughly with the product of the two intensities (see Sec.~\ref{sec::intensity_characteristic}), one would expect a dependence $\propto q_\mathrm{g}(1-q_\mathrm{g})$, which is symmetric with a maximum at $q_\mathrm{g}=0.5$. The simulated dependence is close to this qualitative expectation, but the maximum is slightly shifted towards larger green power fractions. We attribute this asymmetry to saturation of the 589~nm transition from the ground state, such that additional yellow power yields diminishing returns earlier than additional green power. Note that this effect, in particular the location of the maximum, is strongly dependent on intensity and therefore on spot size, as well as on the magnetic field.
	
	From a technological perspective, the maximum is rather broad, and additional power in either laser always increases the 330~nm return flux. The optimization of $q_\mathrm{g}$ is therefore mainly relevant if the total power is limited, e.g.~by the launch optics.
	
	\subsubsection{Repumper fraction}
	
	\begin{figure}[ht]
		\centering
		\includegraphics[width=0.95\columnwidth]{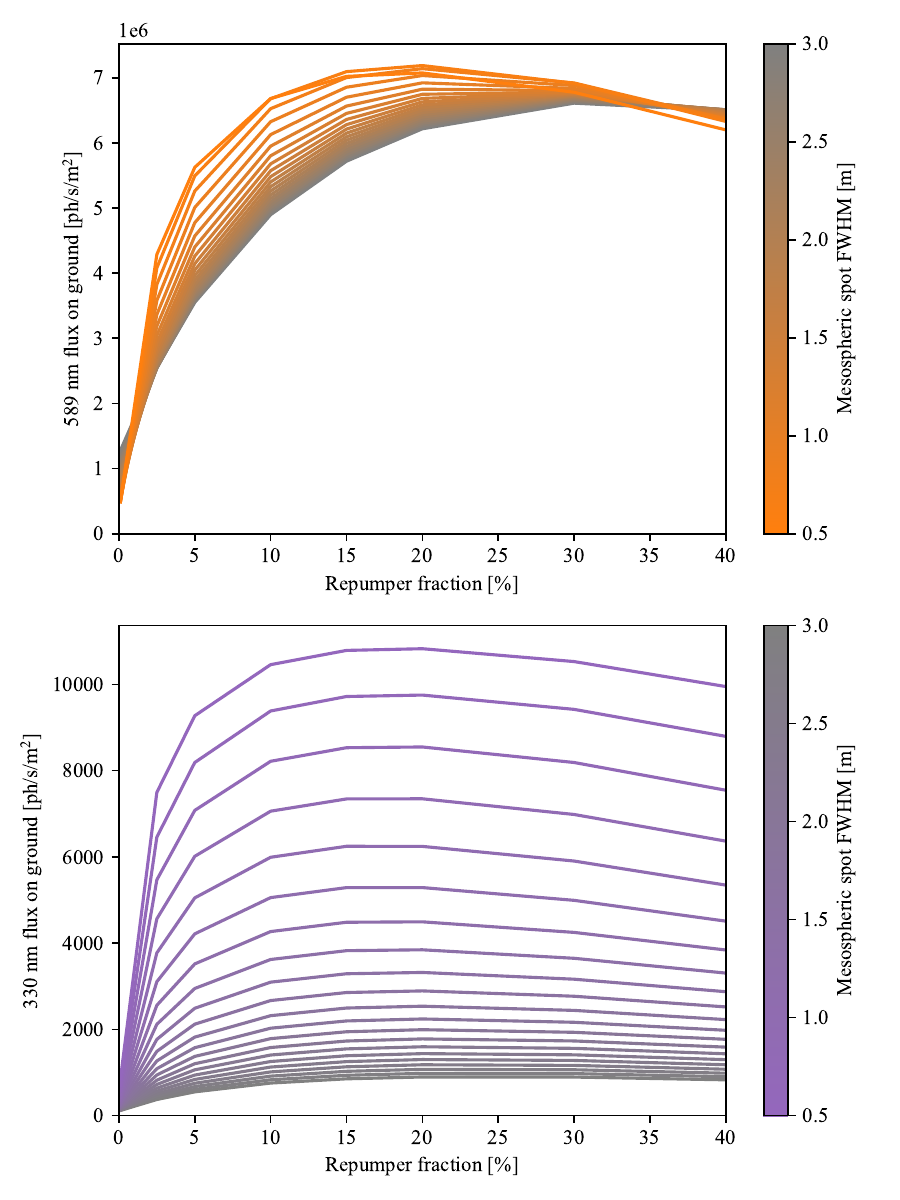}
		\caption{Return flux dependence on the repumper fraction for different spot sizes (see color bar), a yellow laser power of $P_\mathrm{y}=60\,$W and $q_\mathrm{g}=0.5$. Other parameters used for the simulation are shown in Table~\ref{tab:parameters_poly_NEW} and Table~\ref{tab:transmission_at89km_NEW}. \textbf{Top:} 589~nm return flux, showing the well-known maximum at a repumper fraction between 5\% and 30\%. \textbf{Bottom:} 330~nm return flux. Besides the need for optimization to achieve maximum return flux, varying the repumper fraction is a useful scan to check qualitative parameter dependencies experimentally \cite{Ottobeuren2026_inprep}, since for typical setups, it does not alter the power through the launch or pre-launch optics.}
		\label{fig::repumper_ratio}
	\end{figure}
	
	Finally, Fig.~\ref{fig::repumper_ratio} shows the dependence of the return flux on the repumper fraction $q_\mathrm{y}$ for spot sizes between $0.5$~m and $3$~m FWHM. With varying $q_\mathrm{y}$, both the 589~nm and the 330~nm return flux show the qualitative trend known from the monochromatic LGS \cite{Holzloehner2010}. Without repumper, population is lost to the F=1 ground state, which reduces the return flux due to lower population in the cycling transition, and is only replenished by collision and transit processes. Already a few percent of repumper power recover most of this loss. Depending on the intensity and therefore on the spot size, the return flux is maximal around $q_\mathrm{y}\approx 5$--$20\%$ and decreases slowly for larger repumper fractions, since power is taken away from the pump. Notably, the optimal repumper fraction is similar for the 589~nm and the 330~nm return flux, such that the established optimization of the yellow return flux of monochromatic LGSs provides a good starting point for the polychromatic LGS. 
	
	The spot size dependence in Fig.~\ref{fig::repumper_ratio} is opposite for the two colors: up to repumper fraction optimality, the 589~nm return flux stays on a similar order of magnitude with an increase in spot size, while the 330~nm return flux decreases. This is consistent with Fig.~\ref{fig::spot_size_power}, since the spot sizes shown here lie above the optimal spot size for 330~nm return flux, that is in the non-saturated regime where smaller spots favor polychromatic return (see Sec.~\ref{sec::spot_size}).
	
	The repumper fraction scan is particularly useful for comparison with experiment \cite{Ottobeuren2026_inprep}. Unlike the laser power, the repumper fraction can be varied without altering the power through the launch or pre-launch optics, which may cause differences in thermal lensing. Relative repumper scans therefore probe the atomic dynamics largely independently of the launch uncertainties.
	
	\subsubsection{Laser linewidths}\label{sec:scan_linewidth}
\begin{figure*}[t]
		\centering
		\begin{minipage}{0.48\textwidth}
			\centering
			\includegraphics[width=0.95\columnwidth]{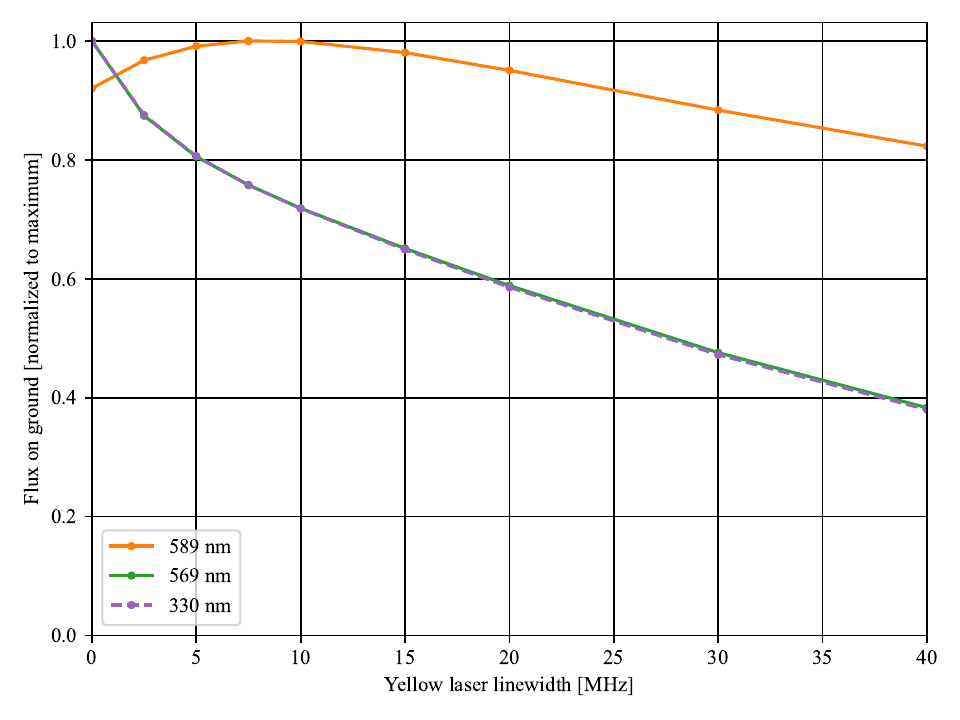}
			\caption{Return flux dependence on the yellow laser linewidth (FWHM) for a laser power of $P_\mathrm{tot}=100\,$W and a spot size of $w_0=0.5$\,m, that is $0.58$\,m FWHM. The shown flux for each return wavelength is normalized to the maximum to show the relative dependence. The yellow return at 589~nm has a maximum between 5-10\,MHz due to saturation mitigation effects. The polychromatic colors, however, immediately decrease. Note that the location of the yellow return maximum is strongly dependent on intensity and therefore also on the spot size. For other parameters used in the simulation, see Table~\ref{tab:parameters_poly_NEW} and Table~\ref{tab:transmission_at89km_NEW}.}
			\label{fig::linewidth_yellow}
		\end{minipage}
		\hfill
		\begin{minipage}{0.48\textwidth}
			\centering
			\includegraphics[width=0.95\columnwidth]{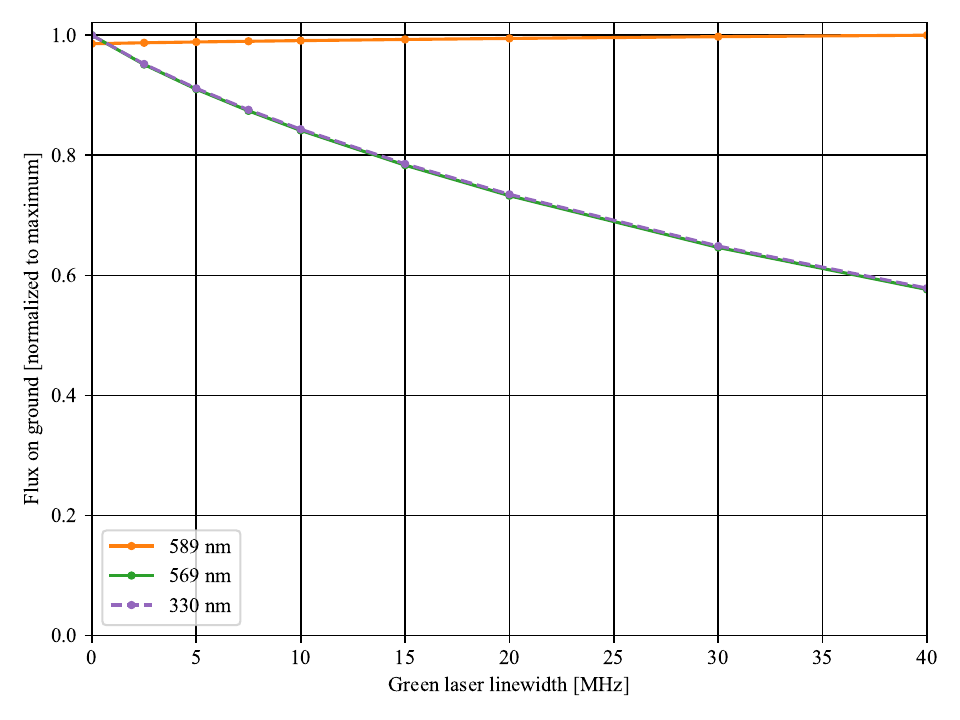}
			\caption{Return flux dependence on the green laser linewidth (FWHM) for a laser power of $P_\mathrm{tot}=100\,$W and a spot size of $w_0=0.5$\,m, that is $0.58$\,m FWHM. The shown flux for each return wavelength is normalized to the maximum to show the relative dependence. The polychromatic colors decrease towards higher linewidths. The yellow return at 589~nm increases by a small amount, since the green laser causes fewer excitations in this case, thereby shifting less population out of the 3P$_{3/2}$ state. For other parameters used in the simulation, see Table~\ref{tab:parameters_poly_NEW} and Table~\ref{tab:transmission_at89km_NEW}.}
			\label{fig::linewidth_green}
		\end{minipage}
	\end{figure*}

	Fig.~\ref{fig::linewidth_yellow} and Fig.~\ref{fig::linewidth_green} show the dependence of the return flux at the different colors on the yellow and green laser linewidths, respectively. In both cases, the polychromatic return flux decays with increasing linewidth.
	
	The yellow return flux at 589~nm, on the other hand, only weakly depends on the linewidth. In case of the yellow linewidth, there is a maximum at around 5-10~MHz for the investigated case. This effect is well-known \cite{Holzloehner2010} and arises due to saturation mitigation, but is strongly dependent on the driving intensity, that is on the investigated power and spot size ($P_\mathrm{tot}=$100\,W and $w_0=$0.5\,m here).
	
	The yellow return flux at 589\,nm depends even more weakly on the green laser linewidth. Since the green laser excites photons out of the 3P$_{3/2}$ state, it reduces the yellow return. Increasing the green laser linewidth decreases the efficiency of this excitation, such that the yellow return increases. This effect is, however, small due to the lower cross-section of the second excitation step.
	
	We note that while our linewidth model agrees with the approach in~\cite{Holzloehner2010} and LGSBloch \cite{Rochester_ADM} for the monochromatic case (see Fig.~\ref{fig::benchmark}), we expect differences for the polychromatic return. Our quantum statistical approach in Sec.~\ref{sec:laser_linewidth} fully includes issues of multi-photon resonance and laser correlations, which are not directly accounted for in the dithering approach of \cite{Holzloehner2010}. The quantum statistical approach, on the other hand, assumes a Lorentzian laser line shape.
	
	\section{Conclusion}\label{sec::conclusion}
	We have developed a general and modular theoretical framework for the dynamics of atomic ensembles driven by an arbitrary number of laser fields and the resulting photon emission, with applications to sodium laser guide stars (LGSs). Monochromatic and polychromatic LGSs emerge as limiting cases of the same formalism, which allowed us to benchmark our approach against the well-established LGSBloch package in the monochromatic case, finding excellent agreement. We applied the framework to the CW bichromatic pLGS based on two-photon excitation of sodium with lasers at 589~nm and 569~nm.
	
	Our central result is that the spot size in the mesosphere plays a crucial role for the polychromatic return flux. In contrast to the 589~nm return flux, which scales linearly with intensity at low intensities and and favors large spots due to mitigation of saturation effects, the 330~nm return flux scales quadratically with intensity, since it requires both lasers. Combined with saturation at high intensities, this leads to a pronounced optimal spot size. At a yellow power of 60~W in the mesosphere, the optimum lies at a spot size of approximately 0.3~m FWHM, where for the considered laser powers and other parameters, the 330~nm return flux on ground is on the order of $10^4$~ph/s/m$^2$, about three orders of magnitude below the 589~nm return flux. This optimal spot size is below the seeing-limited spot size of typically $\approx0.44$~m FWHM at 1~arcsec, such that uplink precompensation is beneficial at moderate powers. We note that small spot sizes are also relevant for reducing centroiding error in envisioned tip/tilt correction schemes \cite{Schoeck2002}, such that the pure return flux argument here even overestimates optimal spot sizes (see \cite{Ottobeuren2026_inprep} for a discussion). Practically, uplink precompensation will therefore be crucial for tip/tilt sensing with pLGSs. Scaling laser power can mitigate this requirement to a certain extent, at the expense of scaling the laser technology.
	
	Future work will compare the model predictions with experimental results from the Allgäuer Volkssternwarte Ottobeuren \cite{Ottobeuren2026_inprep}, a public observatory in southern Germany used for testing polychromatic laser guide star prototypes. With benchmarking and validation from such observation data, the theory can then serve as a tool to systematically explore the feasibility of tip/tilt sensing schemes \cite{Schoeck2002,Hellemeier2026} at large telescope facilities.
	
	Owing to its generality and modularity, our framework can further be applied to a variety of problems beyond bichromatic pLGSs. It may even prove valuable for simulating general atomic physics experiments. The approach essentially provides the explicit dynamical equations and a numerical implementation of many of the effects collected in the Steck reference papers on alkali atoms \cite{Steck_AlkaliData,Steck_Sodium,Steck_Cesium,Steck_Rb87,Steck_Rb85}. In case the atomic structure is known, also other species can be described directly by our theory.
	
	\begin{acknowledgments}
		The authors thank J.~Hellemeier and L.~Yatsenko for helpful discussions. Partial funding was provided by the European Space Agency (ESA) through OSIP grant 4000151208/2026/NL/GLC and the group of Frank Eisenhauer at the Max-Planck-Institute for Extraterrestrial Physics~(MPE).
	\end{acknowledgments}
	
	\newpage
	
	\cleardoublepage
	
	\appendix
	
	\section{Rotating wave approximation for multiple laser fields}\label{app:rot_wave}
	
	In this appendix, we simplify Eq.~\eqref{eq:Hlaserint_def} and Eq.~\eqref{eq:H0_def} by performing a generalization of the rotating wave approximation for multiple laser fields.
	
	\subsection{Standard rotating wave approximation}
	
	We first decompose $\cos(\tilde{\omega}_l t + \phi_l) = \frac{e^{i\tilde{\omega}_l t + i \phi_l} + e^{-i\tilde{\omega}_l t - i\phi_l}}{2}$ and note that $\sigma^+_n$ also evolves roughly with $e^{i\omega_n t}$ and $\sigma^-_n$ with $e^{-i\omega_n t}$. One can then neglect the terms $\sigma^+_n e^{i\tilde{\omega}_l t}$ and $\sigma^-_n e^{-i\tilde{\omega}_l t}$, since they rotate quickly \cite{Allen1987_BOOK,Steck2012_QONotes}. This is the \textit{rotating wave approximation}, which is standard in the literature.
	
	We are then left with
	\begin{widetext}
		\begin{align}
			H_\mathrm{laser,int} &= - \sum_{l \in \textrm{laser fields}} \, \sum_{m \in \textrm{transitions}} \frac{1}{2}\mathbf{E}_l \cdot (\mathbf{d}_m \sigma^+_m e^{-i\tilde{\omega}_l t-i\phi_l} + \mathbf{d}^*_m \sigma^-_m e^{+i\tilde{\omega}_l t+i\phi_l}) \,.
		\end{align}
	We can now move to phasor notation and define the complex electric field $\tilde{\mathbf{E}}_l = \mathbf{E}_l e^{-i\phi_l}$, such that
		\begin{align}
			H_\mathrm{laser,int} =- \sum_{l \in \textrm{laser fields}} \, \sum_{m \in \textrm{transitions}} \frac{1}{2} (\tilde{\mathbf{E}}_l \cdot\mathbf{d}_m \sigma^+_m e^{-i\tilde{\omega}_l t} + \tilde{\mathbf{E}}^*_l \cdot\mathbf{d}^*_m \sigma^-_m e^{+i\tilde{\omega}_l t}) \,.
		\end{align}
	One can then also define the Rabi frequency\footnote{Note that notation differs e.g.~from~\cite{Steck2012_QONotes} here.}
	\begin{align}\label{eq::Rabi_def}
		\Omega_{lm} := -\frac{\tilde{\mathbf{E}}^*_l \cdot\mathbf{d}^*_m}{\hbar}
	\end{align}
	to obtain the standard form \cite{Steck2012_QONotes,Allen1987_BOOK}
		\begin{align}
			H_\mathrm{laser,int} &= \sum_{l \in \textrm{laser fields}} \, \sum_{m \in \textrm{transitions}} \frac{\hbar}{2} (\Omega^*_{lm} \sigma^+_m e^{-i\tilde{\omega}_l t} + \Omega_{lm} \sigma^-_m e^{+i\tilde{\omega}_l t}) \,. \label{eq::H_drive_init}
		\end{align}
	\end{widetext}
	
	\subsection{Detuning Hamiltonian for multiple laser fields}\label{app:rot_wave:detuning}
	
	\subsubsection{Unitary transformation}\label{app:rot_wave:detuning:unitary}
	We can now attempt to find a unitary transformation for the Hamiltonian $H_\mathrm{laser} = H_0 + H_\mathrm{int}$ such that the explicit time-dependence disappears.
	
	A useful ansatz for the unitary is $U(t) = \exp(it\sum_{u \in \textrm{levels}} \chi_u \ket{u}\bra{u})$, where $\chi_u$ is yet to be determined. The transformed Hamiltonian is then
	\begin{widetext}
		\begin{align}
			H_\mathrm{drive} &= U(t) H_\mathrm{laser} U^\dagger(t) + i \hbar \dot{U}(t) U^\dagger \nonumber
			\\
			&= \sum_{n \in \mathrm{levels}} \hbar (\omega_n - \chi_n) \ket{n}\bra{n} + \sum_{l \in \textrm{laser fields}} \, \sum_{m \in \textrm{transitions}} \frac{\hbar}{2} (\Omega^*_{lm} \sigma^+_m e^{-i\tilde{\Delta}_{lm} t} + \Omega_{lm} \sigma^-_m e^{+i\tilde{\Delta}_{lm} t}) \,,
		\end{align}
	\end{widetext}
	where $\tilde{\Delta}_{lm} = \tilde{\omega}_l - [\chi_{e(m)} - \chi_{g(m)}]$.
	
	Next, we have to choose appropriate $\chi_n$ for each level $n$ to eliminate the time dependence. However, the time-dependence of the above Hamiltonian cannot always be fully eliminated without further approximation. The reason is that unitary transformations only act on the \textit{levels}, but we have a separate frequency $\Delta_{lm}$ associated with each \textit{transition-field pair}. So we can only eliminate one of the frequencies per transition by appropriate choice of the $\chi_n$. For more than one laser field per level, this may be insufficient to eliminate the full time dependence.
	
	We can make progress using an approximation very similar to the standard rotating wave approximation. To this end, we note that the laser fields are usually \textit{near-resonant} with one or multiple transitions. We now assume that there is no transition with multiple near-resonant laser fields. The corresponding laser field index $l$ can then be determined uniquely from the transition index, which we denote as a mapping $l=l(m)$. For these field-transition pairs, we can then choose the $\chi_n$ such that $\tilde{\Delta}_{l(m),m}$ is zero.
	
	All other transitions will have a non-zero $\tilde{\Delta}_{l\neq l(m),m}$ which is still on the order of the laser frequencies, such that the corresponding terms can be neglected, similarly to the rotating wave approximation above. Within this multi-level / multi-field rotating wave approximation \cite{Allen1987_BOOK,Steck2012_QONotes,Cohen-Tannoudji1998b,Shore1990}, we get
	\begin{widetext}
		\begin{align}
			H_\mathrm{drive} &\approx \sum_{n \in \mathrm{levels}} \hbar (\omega_n - \chi_n) \ket{n}\bra{n} + \sum_{l \in \textrm{laser fields}} \, \sum_{m \in \textrm{transitions}} \delta_{l,l(m)} \frac{\hbar}{2} (\Omega^*_{lm} \sigma^+_m + \Omega_{lm} \sigma^-_m ) \nonumber
			\\
			&= \sum_{n \in \mathrm{levels}} \hbar (\omega_n - \chi_n) \ket{n}\bra{n} + \sum_{m \in \textrm{transitions}} \frac{\hbar}{2} (\Omega^*_{m} \sigma^+_m + \Omega_{m} \sigma^-_m ) \,,
		\end{align}
	\end{widetext}
	where $\Omega_m = \Omega_{l(m),m}$.
	
	Strictly speaking, $l(m)$ is not invertible, since a single physical laser field may drive multiple transitions (e.g.~already in the monochromatic sodium LGSs, the yellow laser drives multiple hyperfine transitions). For notational convenience, we adopt a convention where each laser field is split into multiple ``sub-fields'' (one per transition that the laser is near-resonant with), such that we can invert the transition-field mapping as $m=m(l)$. This notation is more convenient, a laser field then applies to a concrete transition. To distinguish the two concepts, we refer to such a transition-specific laser fields as ``laser drives''.
	
	We can then write
	\begin{widetext}
		\begin{align}
			H_\mathrm{drive} &\approx \sum_{n \in \mathrm{levels}} \hbar (\omega_n - \chi_n) \ket{n}\bra{n} + \sum_{l \in \textrm{laser drives}} \frac{\hbar}{2} (\Omega^*_{l} \sigma^+_l + \Omega_{l} \sigma^-_l ) \,, \label{eq::H_rot_frame_app}
		\end{align}
	\end{widetext}
	where the sigma-operators are associated with the excited state $e(l)$ and the ground state $g(l)$. Together with the definition of the detuning $\Delta_n = \chi_n - \omega_n$, this equation is Eq.~\eqref{eq::H_rot_frame} in the main text.
	
	\subsubsection{Detuning solution}\label{app:rot_wave:detuning:detuning}
	
	Now the remaining question is how to choose the $\chi_n$ such that $\tilde{\Delta}_{l,m(l)} = 0$ for all laser fields. For the special case where each excited state only has a single field applied to it, we could simply choose $\chi_{e(l)}=\tilde{\omega_l}$. However, this is not always the case. E.g.~for the polychromatic guide star, the green laser connects multiple hyperfine levels of $3^{2}$P$_{3/2}$ to the same upper level $4^2$D$_{5/2}$ (or hyperfine sublevels thereof), such that this prescription fails. The general case is more complicated and the mathematical treatment is outlined in the following.
	
	Formally, we are trying to solve the equation
	\begin{align}
		\tilde{\Delta}_{l} = \tilde{\omega}_l - [\chi_{e(l)} - \chi_{g(l)}] = 0 \,,
	\end{align}
	for all laser fields $l$. To make this problem more intuitive, let us turn it into a matrix equation. Let $\boldsymbol{\chi}^T = [\chi_1, \chi_2, \dots, \chi_N]$ be the vector of the $\chi$-parameters, where $N$ is the number of {levels}. We can then write the above equation in the form
	\begin{align}\label{eq:detuning_constraint_eq}
		\mathbf{A}\boldsymbol{\chi} = \tilde{\boldsymbol{\omega}} \,.
	\end{align}
	Note, however, that this is not a square matrix, since the vector of the chi-parameters has the dimension of the number of \textit{levels}, but the amount of equations is related to the number of \textit{laser fields}. The system may therefore be over- or underdetermined.
	
	If it is overdetermined, there will still be a solution if a physical system is considered, since the equations will be self-consistent, that is detuning loops add up to zero. In either case, the matrix $\mathbf{A}$ will not be invertible, since there is a gauge degree of freedom left to be chosen. There can therefore be \textit{multiple solutions} to the equations.
	
	To solve this problem, we employ a singular value decomposition (SVD) of the matrix $\mathbf{A}$. It reads
	\begin{align}
		\mathbf{A} = \mathbf{U} \, \boldsymbol{\Sigma} \, \mathbf{V}^T \,,
	\end{align}
	where $\boldsymbol{\Sigma}$ is a diagonal matrix of the singular values and $\mathbf{U}$ ($\mathbf{V}$) is the left (right) eigenvector matrix.
	
	With this decomposition, we can first of all check if the equation system is consistent. This can be done by computing the orthogonal residual vector
	\begin{align}
		\mathbf{r}_\perp \equiv (\mathbf{I} - \mathbf{U} \mathbf{U}^T)\,\tilde{\boldsymbol{\omega}} \,,
	\end{align}
	which has to be zero for consistency.
	
	We can further compute the solutions of the constraint equation Eq.~\eqref{eq:detuning_constraint_eq}. We first define the so-called Moore-Penrose pseudo-inverse
	\begin{align}
		\mathbf{A}^+ = \mathbf{U} \, \boldsymbol{\Sigma}^+ \, \mathbf{V}^T \,,
	\end{align}
	where $\boldsymbol{\Sigma}^+$ is a diagonal matrix that contains the inverses of the singular values if they are non-zero and zero if they are zero. The \textit{minimal-norm} solution to the constraint equation \cite{Golub1996} is then given by
	\begin{align}
		\boldsymbol{\chi}^\star = \mathbf{A}^+ \, \tilde{\boldsymbol{\omega}} \,.
	\end{align}
	The remaining solutions can be constructed by computing the right null-vectors of the matrix. Organizing them into the right nullspace matrix $\mathbf{Z}$, the general solution is
	\begin{align}
		\boldsymbol{\chi} = \boldsymbol{\chi}^\star + \mathbf{Z} \boldsymbol{\alpha}  \,,
	\end{align}
	where $\boldsymbol{\alpha}$ is the gauge vector, that is it can be chosen freely and has the dimension of the right nullspace.
	
	Now the solution we would like to find is one with minimal unnecessary diagonal frequency terms in the Bloch equations. We therefore do not want to minimize the norm of $\boldsymbol{\chi}$ (which yields the solution $\boldsymbol{\chi}^\star$), but $\tilde{\boldsymbol{\chi}} = \boldsymbol{\chi} - \boldsymbol{\omega}$, where $\boldsymbol{\omega}$ is the vector of the level frequencies $\omega_n$. This can be done by substitution, finding the Moore-Penrose pseudoinverse for $\tilde{\boldsymbol{\chi}}$ and then working backwards. The resulting solution $\boldsymbol{\chi}_\mathrm{detuning}$ is
	\begin{align}
		\boldsymbol{\chi}_\mathrm{detuning} = \boldsymbol{\omega} + \mathbf{A}^+ \, \left( \tilde{\boldsymbol{\omega}} - \mathbf{A}\,\boldsymbol{\omega}\right) = \boldsymbol{\chi}^\star + \boldsymbol{\omega} - \mathbf{A}^+ \, \mathbf{A}\,\boldsymbol{\omega}\,. \label{eq::detuning_sol}
	\end{align}
	
	\section{Quantum statistical model for the laser linewidth}\label{app:linewidth_deriv}
	A model including laser linewidth can be set up similarly to Eq.~\eqref{eq::H_drive_init} with an additional time-dependent stochastic phase $\phi_l(t)$ added to the laser oscillation exponent, such that
	\begin{widetext}
		\begin{align}
			H_\mathrm{lw} &= \sum_{n \in \mathrm{levels}} \omega_n \ket{n}\bra{n} + \sum_{l \in \textrm{laser fields}} \, \sum_{m \in \textrm{transitions}} \frac{\hbar}{2} (\Omega^*_{lm} \sigma^+_m e^{-i[\tilde{\omega}_l t + \phi_l(t)]} + \Omega_{lm} \sigma^-_m e^{+i[\tilde{\omega}_l t + \phi_l(t)]}) \,. \label{eq::H_drive_init_stoch}
		\end{align}
	\end{widetext}
	Here, $\phi_l(t)$ is not a simple function of time, but a \textit{stochastic process}. That is the laser linewidth is modeled by statistical fluctuations of the laser phase.
	
	In our case, we will assume a \textit{Wiener process} / phase diffusion process, which results in the assumed Lorentzian line shape. It can be expressed in vector-matrix notation for the different laser fields as
	\begin{align}
		d \boldsymbol{\phi}(t) = \sqrt{2} \mathbf{L} d\mathbf{W}_t \,,
	\end{align}
	where $d\mathbf{W}_t$ is a standard Wiener process increment. It has the following statistical properties
	\begin{enumerate}
		\item The increments $d\mathbf{W}_t = \mathbf{W}_{t+dt} - \mathbf{W}_t$ are Gaussian, mean 0, variance $dt$.
		\item The increments are statistically independent for disjoint time intervals.
		\item Multiplication follows the following It\^{o} calculus rules (in vector form)
		\begin{itemize}
			\item $d\mathbf{W}_t d\mathbf{W}_t^T = \mathbb{I} dt$,
			\item $d\mathbf{W}_t \, dt = dt \, d\mathbf{W}_t = 0$,
			\item $dt^2 = 0$.
		\end{itemize}
		\item The vector It\^{o} lemma applies. That is if $f$ is a function of t and the stochastic process $\boldsymbol{\phi}_t$ written as $f(\boldsymbol{\phi}_t, t)$, then
		\begin{align}
			df = \frac{\partial f}{\partial t} dt + \sum_i \frac{\partial f}{\partial \boldsymbol{\phi}_{t,i}} d\boldsymbol{\phi}_{t,i} + \sum_{i,j} \mathbf{D}_{ij} \frac{\partial^2 f}{\partial \boldsymbol{\phi}_{t,i} \partial \boldsymbol{\phi}_{t,j}}\,dt \,.
		\end{align}
	\end{enumerate}
	
	Here, $\mathbf{D} := \mathbf{L} \mathbf{L}^T$ is the \textit{linewidth (diffusion) matrix}. If the lasers are independent, one obtains a diagonal linewidth matrix $\mathbf{D} = \mathrm{diag}\left(\gamma^\mathrm{laser}_{1}, \dots, \gamma^\mathrm{laser}_{L}\right)$. If all lasers are phase-locked, the expression is single mode $\mathbf{D}=\mathbf{u}\mathbf{u}^T$, where $\mathbf{u}^T = \left(\sqrt{\gamma^\mathrm{laser}_{1}}, \dots, \sqrt{\gamma^\mathrm{laser}_{L}}\right)$.
	
	With this setup, we can derive an \textit{effective dephasing} term that represents the laser linewidth. Similarly to Appendix~\ref{app:rot_wave:detuning:unitary}, we now apply a unitary transformation that gets rid of the time dependencies. We can first get rid of the normal frequency oscillation exactly as is done in Appendix~\ref{app:rot_wave:detuning:unitary}. The stochastic terms can then subsequently be removed by an additional unitary transformation
	\begin{align}
		U_\mathrm{stoch} = \exp(i\sum_{u \in \textrm{levels}} \boldsymbol{\vartheta}^\mathrm{stoch}_u(t) \ket{u}\bra{u}) \,.
	\end{align}
	In fact, the $\boldsymbol{\vartheta}_\mathrm{stoch}$ vector solution can be obtained directly from the Moore-Penrose pseudoinverse that was derived in  Appendix~\ref{app:rot_wave:detuning:unitary} as
	\begin{align}
		\boldsymbol{\vartheta}(t) = \mathbf{A}^+ \boldsymbol{\phi}(t) \,.
	\end{align}
	Due to the stochasticity, it is easier to apply this unitary transformation directly on the density matrix equation of motion (EOM) level. This yields exactly the same Hamiltonian as in Eq.~\eqref{eq::H_rot_frame} and, applying It\^{o} calculus, an additional stochastic term such that
	\begin{align}
		\dot{\rho} = -\frac{i}{\hbar} \big[H'_\mathrm{int}; \, \rho \big] - \sum_{n,m \in \mathrm{levels}} G_{nm} \big[\ket{n}\bra{n};\, \big[\ket{m}\bra{m};\, \rho\big]\big] \,,
	\end{align}
	where
	\begin{align}
		\mathbf{G} = \mathbf{A}^+ \, \mathbf{D} \, \left(\mathbf{A}^+\right)^T \,.
	\end{align}
	These equations are the result used in the main text.
	
	\section{Magnetic dipole operator matrix elements}\label{app:magnetic_field_Deriv}
	The matrix elements of the operators $\mathbf{S}$, $\mathbf{L}$ and $\mathbf{I}$ in the hyperfine basis can be expanded in terms of Wigner symbols and Clebsch-Gordan coefficients using the Wigner-Eckart theorem \cite{Edmonds1957,Varshalovich1988,Steck2012_QONotes,Auzinsh2010}, where 	we work in the Condon-Shortley phase convention \cite{Edmonds1957,Varshalovich1988}. Defining
	\begin{widetext}
		\begin{align}
			\braket{n',L',J',I',F',m'_F | L_q | n,L,J,I,F,m_F} 
			&=: L_{q,nLIJFm_F}^{n'L'I'J'F'm'_F} \label{eq::L_matrix}
			\\
			\braket{n',L',J',I',F',m'_F | S_q | n,L,J,I,F,m_F} 
			&=: S_{q,nLIJFm_F}^{n'L'I'J'F'm'_F} \label{eq::S_matrix}
			\\
			\braket{n',L',J',I',F',m'_F | I_q | n,L,J,I,F,m_F} 
			&=: I_{q,nLIJFm_F}^{n'L'I'J'F'm'_F} \,, \label{eq::I_matrix}
		\end{align}

    we can then write out the magnetic field Hamiltonian by expanding the dot product in the spherical basis as
	\begin{align}
		H_B =& \frac{\mu_B}{\hbar} \sum_q (-1)^q (g_S {S}_q + g_L {L}_q + g_I {I}_q) {B}_{-q} \nonumber
		\\
		=& \sum_{nLJIFm_F,n'L'J'I'F'm'_F} \frac{\mu_B}{\hbar} \sum_q \left[(-1)^q \left(g_S {S}_{q,nLIJFm_F}^{n'L'I'J'F'm'_F} + g_L {L}_{q,nLIJFm_F}^{n'L'I'J'F'm'_F} - g_I {I}_{q,nLIJFm_F}^{n'L'I'J'F'm'_F} \right) {B}_{-q} \right] \nonumber
		\\
		& \qquad \qquad \qquad \qquad \qquad \qquad \times \ket{n',L',J',I',F',m'_F}\bra{n,L,J,I,F,m_F} \nonumber
		\\
		=& \sum_{xy} H^B_{xy} \ket{x} \bra{y} \nonumber \,,
	\end{align}
	where $x=\{n',L',J',I',F',m'_F\}$ and $y=\{n,L,J,I,F,m_F\}$, and
		\begin{align}
			H^B_{xy} = \frac{\mu_B}{\hbar} \sum_q \left[(-1)^q \left(g_S {S}_{q,nLIJFm_F}^{n'L'I'J'F'm'_F} + g_L {L}_{q,nLIJFm_F}^{n'L'I'J'F'm'_F} - g_I {I}_{q,nLIJFm_F}^{n'L'I'J'F'm'_F} \right) {B}_{-q} \right]\,.
		\end{align}
	\end{widetext}
	
	\section{Fluorescence operator derivation}\label{app:fluorescence_op_derivation}
	In this appendix, we derive the fluorescence operator for photon emission.
	
	\subsection{Electromagnetic Hamiltonian}
	In the main text, we introduced the Hamiltonian $H_\mathrm{laser,int}$ on a semi-classical level. To derive the fluorescence operator describing photon emission, we consider the quantum mechanical description of the atom interacting with the electromagnetic field \cite{CohenTannoudji1997,Scully1997}
	\begin{align}\label{eq:H_em}
		H_\mathrm{em} = -\hat{\mathbf{d}} \cdot \hat{\mathbf{E}}(\mathbf{r}_\mathrm{atom}) \,,
	\end{align}
	where $\hat{\mathbf{d}} = \sum_{m \in \mathrm{transitions}} \hat{\mathbf{d}}_m$. The electromagnetic field operator can be expressed as \cite{CohenTannoudji1997,Scully1997}
	\begin{align}
		\hat{\mathbf{E}}(\mathbf{r}) = i \sqrt{\frac{\hbar}{2 \epsilon_0}} \int \frac{d^3\mathbf{k}}{(2\pi)^{3/2}} \sum_{\xi} \sqrt{\omega_k} \bigg(& \hat{a}_{\mathbf{k}\xi} \, \boldsymbol{\epsilon}_{\mathbf{k}\xi}e^{i\mathbf{k}\cdot{r}} \nonumber
		\\
		&- \hat{a}^\dagger_{\mathbf{k}\xi} \,\boldsymbol{\epsilon}^*_{\mathbf{k}\xi} e^{-i\mathbf{k}\cdot{r}}\bigg) \,,
	\end{align}
	where $\omega_k = ck$, $\xi\in\{1,2\}$ labels the transverse polarizations, $\epsilon_{\mathbf{k}\lambda}$ is the corresponding polarization unit vector, and $\hat{a}_{\mathbf{k}\lambda}$ ($\hat{a}^\dagger_{\mathbf{k}\lambda}$) is the photon lowering (raising) operator.
	
	Spontaneous emission (SE) corresponds to the process of de-exciting the atom and creating a photon. Setting $\mathbf{r}_\mathrm{atom}=0$ for simplicity, the relevant part of the electromagnetic Hamiltonian Eq.~\eqref{eq:H_em} is then
	\begin{align}
		H_\mathrm{em,SE} = - \hat{\mathbf{d}}^- \cdot \hat{\mathbf{E}}^+ \,,
	\end{align}
	where $\hat{\mathbf{E}}^+ = -i \sqrt{\frac{\hbar}{2 \epsilon_0}} \int \frac{d^3\mathbf{k}}{(2\pi)^{3/2}} \sum_{\xi} \sqrt{\omega(k)} \hat{a}^\dagger_{\mathbf{k}\xi} \,\boldsymbol{\epsilon}^*_{\mathbf{k}\xi}$ such that $\hat{\mathbf{E}}(\mathbf{r}) = \hat{\mathbf{E}}^+(\mathbf{r}) + \hat{\mathbf{E}}^-(\mathbf{r})$ and
	\begin{align}
		\hat{\mathbf{d}}^-&=\sum_{d \in \mathrm{decays}}\mathbf{d}^*_d \sigma^-_d  \,, \label{eq::dp_exp}
	\end{align}
	where $\omega(k)=ck=c|\mathbf{k}|$.
	
	Note that for this interaction between the atom and the vacuum field, we are summing over \textit{decays} while for the laser field driving Hamiltonian Eq.~\eqref{eq::H_drive_int}, the dipole moment was resolved via the \textit{transitions}. The two identities capture different parts of our modular framework, providing additional flexibility (e.g.~if not all radiative transitions are driven by a laser field).
	
	Further note that our convention for the $\pm$ superscripts of the electric field and dipole operators is opposite to what is usually adopted in Glauber detection theory \cite{Glauber1963} and chosen such that Eq.~\ref{eq::dp_exp} has aligned signs.
	
	\subsection{Return flux}\label{eq::return_flux_viaSpectrum}
	
	\subsubsection{Source field expansion}
	Solving the Heisenberg equations of motion for the dipoles coupled to the radiation field and in the radiation limit $|\mathbf{r}-\mathbf{r}_\mathrm{atom}|\gg \lambda$, one can then show that
		\begin{align}
			\hat{\mathbf{E}}^+_\mathrm{source}(\mathbf{r}, t) = \frac{1}{4\pi\epsilon_0 c^2 \, r} P_\perp\left(\hat{\Omega}(\mathbf{r})\right) \, \ddot{\hat{\mathbf{d}}}^+\left(t_\mathrm{ret}(r)\right) \nonumber
			\\
			= \frac{1}{4\pi\epsilon_0 c^2 \, r} P_\perp\left(\hat{\Omega}(\mathbf{r})\right) \, \sum_{d \in \mathrm{decays}} \omega_d^2 \, \mathbf{d}^{\mathstrut}_{d,\xi} \, \sigma^+_d\left(t_\mathrm{ret}(\mathbf{r})\right)
		\end{align}
	where $P_\perp(\hat{\mathbf{n}}) = \mathbb{I} - \hat{\mathbf{n}}\hat{\mathbf{n}}^T$, $\hat{\Omega}(\mathbf{r}) = \frac{\mathbf{r}-\mathbf{r}_\mathrm{atom}}{|\mathbf{r}-\mathbf{r}_\mathrm{atom}|}$, and the retarded time is $t_\mathrm{ret}(\mathbf{r})=t-\frac{|\mathbf{r}-\mathbf{r}_\mathrm{atom}|}{c}$.
	
	\subsubsection{Fluorescence spectrum}
	The fluorescence spectrum is then obtained from the quantum Wiener-Khinchin theory as \cite{Scully1997,Mandel1995}
	\begin{align}
		S_{\xi\xi'}(\mathbf{r}, \omega) &= \frac{1}{2\pi} \int_{-\infty}^{\infty} d\tau \, e^{i\omega \tau} \, \langle \hat{\mathbf{E}}_\xi^+(\mathbf{r}, 0) \hat{\mathbf{E}}_{\xi'}^-(\mathbf{r}, \tau)  \rangle \,.
	\end{align}
	
	\subsubsection{Total spectral window flux}
	Without polarization resolution and in a detection wavelength range $[\lambda-\delta\lambda, \lambda+\delta\lambda]$, which corresponds to a range $[k_\mathrm{min}, k_\mathrm{max}]$ in wavenumber space or $[\omega_\mathrm{min}, \omega_\mathrm{max}]$ in angular frequency space, we then get the emitted photon flux into solid angle $\Omega$ (in units of photons/s/sr/atom) as
	\begin{align}
		\psi_{\lambda,\delta\lambda}(\Omega) &= 2\epsilon_0 c \sum_{\xi} \int_{\omega_\mathrm{min}}^{\omega_\mathrm{max}} \frac{d\omega}{\hbar \omega} \, r^2 \, S_{\xi\xi}(\mathbf{r}, \omega) \,.
	\end{align}
	This expression still requires the evaluation of two-time expectation values, which constitutes significant computational challenges even in the Markovian limit where the quantum regression theorem applies. However, we can make a further well-applicable approximation to circumvent this issue. Specifically, we approximate
	\begin{align}
		\int_{\omega_\mathrm{min}}^{\omega_\mathrm{max}} \frac{d\omega}{\hbar \omega} \sum_{d,d'\in \mathrm{decays}} \rightarrow \int_{-\infty}^{\infty} d\omega \sum_{d,d'\in \mathrm{decays}} \frac{\Theta_{\omega_d \in [\omega_\mathrm{min}, \omega_\mathrm{max}]}}{\hbar\sqrt{\omega_d \omega_{d'}}} \,,
	\end{align}
	which assumes that only transitions in the detection range contribute significantly and other transitions are far off in frequency.
	
	With this mapping, we can write the return flux in terms of one-time expectation values as
	\begin{widetext}
		\begin{align}
			\psi_{\lambda,\delta\lambda}(\Omega) &\approx \frac{1}{8\pi^2\epsilon_0 \hbar c^3} \sum_{d,d'\in\textrm{decays w/ } \omega_d \in [\omega_\mathrm{min}, \omega_\mathrm{max}]} \omega_d^{3/2}\omega_{d'}^{3/2} \, \mathbf{d}^*_d \cdot P_\perp(\hat{\Omega}) \cdot {\mathbf{d}}_{d'} \, \mathrm{Tr}\left[ \rho_\mathrm{ss} \sigma^+_{d'} \sigma^-_d \right] \,.
		\end{align}
	\end{widetext}
	This equation can also be expressed as
	\begin{align}
		\psi_{\lambda,\delta\lambda}(\Omega) =  \mathrm{Tr}\left[ \rho_i \hat{F} \right]
	\end{align}
	in terms of the fluorescence operator
	\begin{widetext}
		\begin{align}
			\hat{F} = \sum_{d,d'\in \mathrm{decays}} \frac{\omega_d^{3/2}\omega_{d'}^{3/2}}{8 \pi^2 \hbar\epsilon_0 c^3}\left(\mathbf{d}^*_d \cdot P_\perp(\hat{\Omega}) \cdot {\mathbf{d}}_{d'}\right) \Theta_{\omega_d \in [\omega_\mathrm{min}, \omega_\mathrm{max}]} \,, \label{eq::fluor_op_app}
		\end{align}
	\end{widetext}
	which is Eq.~\eqref{eq::fluor_op_main} in the main text.
	
	\subsection{Alternative approach - Perturbation theory in the long-time limit}
	The above derivation contains approximations which may only hold in certain cases. In particular, the treatment of interference of different transitions is highly dependent on the type of time-averaging one employs for the detector. In this section, we consider an alternative approach using perturbation theory in the long-time limit, similarly to how Fermi's golden rule \cite{Sakurai2020} is derived.
	
	\subsubsection{Photon emission}
	For an initial state of definite energy, one could employ Fermi's golden rule \cite{Sakurai2020} to compute the rate of photon emission at a given energy. In our case, however, we may have superpositions or even mixed initial states encoded in the steady-state $\rho_\mathrm{ss}$. We therefore derive the photon emission directly from perturbation theory, treating the steady-state as the initial state of the emission process.
	
	\paragraph{Perturbation theory}
	Our initial state is assumed to be the atom in an arbitrary state defined by the density matrix $\rho_i$ and the field in the vacuum, such that the combined state is $\tilde{\rho}_i = \rho_i \otimes \ket{0}\bra{0}$.
	
	We are detecting emitted photons, potentially in a range of wavelengths. For now, let us define an abstract photon detection operator $\Pi_\mathrm{ph}$ such that the probability of photon emission at time $t$ is $P(t) = \mathrm{Tr}[\Pi_\mathrm{ph}\rho(t)]$, where $\rho(t)$ is the density matrix evolved from $\rho_i$ under the spontaneous emission Hamiltonian perturbation.
	
	To leading nontrivial order, a Dyson expansion of the propagator in the interaction picture then shows that the probability can be written as
	\begin{align}
		P(t) = \mathrm{Tr}\left[\Pi_\mathrm{ph} U^{\mathstrut}_{I,1}(t) \tilde{\rho}_i U_{I,1}^\dagger(t) \right] \,,
	\end{align}
	where
	\begin{align}
		U_{I,1}(t) = -\frac{i}{\hbar} \int_0^t dt' \, H_\mathrm{em,SE}(t') \,.
	\end{align}
	Strictly speaking, the full electromagnetic interaction Hamiltonian should enter here. By replacing it with the spontaneous emission part, we are anticipating that the other terms do not contribute for the initial and final states considered here.
	
	Next, we define the photon detection operator more precisely. In practice, we again measure a range of wavelengths $[\lambda-\delta\lambda, \lambda+\delta\lambda]$, which corresponds to a range $[k_\mathrm{min}, k_\mathrm{max}]$ in wavenumber space or $[\omega_\mathrm{min}, \omega_\mathrm{max}]$ in angular frequency space. It is, however, more useful to derive the detection probability for a concrete photon state first and then sum later, since they do not interfere.
	
	We also do not resolve the final atomic state. In leading nontrivial order, only single photons are emitted, such that we can then write
	\begin{align}
		\Pi_\mathrm{ph}(\mathbf{k}, \xi) = \mathbb{I}_\mathrm{A} \otimes \ket{1_{\mathbf{k}\xi}}\bra{1_{\mathbf{k}\xi}} \,,
	\end{align}
	where $\mathbb{I}_\mathrm{A}$ is the identity operator on the atomic subspace.
	
	Substituting, we then get
	\begin{widetext}
		\begin{align}
			P(\mathbf{k},\xi; \, t) &= \frac{1}{\hbar^2} \int_0^t dt' \int_0^t dt'' \, \mathrm{Tr}\left[\mathbb{I}_\mathrm{A} \otimes \ket{1_{\mathbf{k}\xi}}\bra{1_{\mathbf{k}\xi}} \hat{\mathbf{d}}^-(t') \cdot \hat{\mathbf{E}}^+(t') \rho_i \otimes \ket{0}\bra{0} \hat{\mathbf{d}}^+(t'') \cdot \hat{\mathbf{E}}^-(t'') \right] \nonumber
			\\
			&= \frac{1}{\hbar^2} \int_0^t dt' \int_0^t dt'' \, \mathrm{Tr}\left[ \left( \bra{1_{\mathbf{k}\xi}}\hat{\mathbf{E}}^+(t') \ket{0} \cdot \hat{\mathbf{d}}^-(t') \right)\rho_i \left(\hat{\mathbf{d}}^+(t'') \cdot \bra{0}\hat{\mathbf{E}}^-(t'') \ket{1_{\mathbf{k}\xi}} \right) \right] \nonumber
			\\
			&= \frac{\omega(k)}{2 \hbar\epsilon_0 (2\pi)^3} \int_0^t dt' \int_0^t dt'' \, \mathrm{Tr}\left[ \left(\boldsymbol{\epsilon}^*_{\mathbf{k}\xi} \cdot \hat{\mathbf{d}}^-(t') \right)\rho_i \left(\hat{\mathbf{d}}^+(t'') \cdot \boldsymbol{\epsilon}_{\mathbf{k}\xi} \right) \right] e^{i\omega(k) (t'-t'')} \nonumber
			\\
			&= \frac{\omega(k)}{2 \hbar\epsilon_0 (2\pi)^3} \sum_{d,d'\in \mathrm{decays}} \left(\boldsymbol{\epsilon}^*_{\mathbf{k}\xi} \cdot {\mathbf{d}}^*_d \right) \left({\mathbf{d}}_{d'} \cdot \boldsymbol{\epsilon}_{\mathbf{k}\xi} \right) \mathrm{Tr}\left[ \sigma^-_d \rho_i \sigma^+_{d'} \right] \int_0^t dt' \int_0^t dt'' \, e^{i(\omega(k)-\omega_d) t'} e^{-i (\omega(k) - \omega_{d'})t''} \,.
		\end{align}
	\end{widetext}
	
	From this probability, we can construct the emission rate as the long-time limit $\Gamma(\mathbf{k}, \xi)=\lim_{t\rightarrow\infty} \frac{1}{t}P(\mathbf{k},\xi; \, t)$, similarly to what is done in the derivation of Fermi's golden rule. With the mathematical identity
	\begin{align}
		\lim_{t\rightarrow\infty} \frac{1}{t} \int_0^t dt' \int_0^t dt'' \, e^{i(\omega-\omega_d) t'} e^{-i (\omega - \omega_{d'})t''} \nonumber
		\\
		= 2\pi \delta(\omega-\omega_d) \delta_{\omega-\omega_d, \omega-\omega_{d'}} \,,
	\end{align}
	we get
	\begin{widetext}
		\begin{align}
			\Gamma(\mathbf{k}, \xi) &= \frac{\omega(k)}{8 \pi^2 \hbar\epsilon_0} \sum_{d,d'\in \mathrm{decays}} \left(\boldsymbol{\epsilon}^*_{\mathbf{k}\xi} \cdot {\mathbf{d}}^*_d \right) \left({\mathbf{d}}_{d'} \cdot \boldsymbol{\epsilon}_{\mathbf{k}\xi} \right) \mathrm{Tr}\left[ \sigma^-_d \rho_i \sigma^+_{d'} \right] \delta(\omega(k)-\omega_d) \delta_{\omega(k)-\omega_d, \omega(k)-\omega_{d'}}
		\end{align}
	\end{widetext}
	
	\begin{figure*}[ht]
		\centering
		\includegraphics[width=0.95\textwidth]{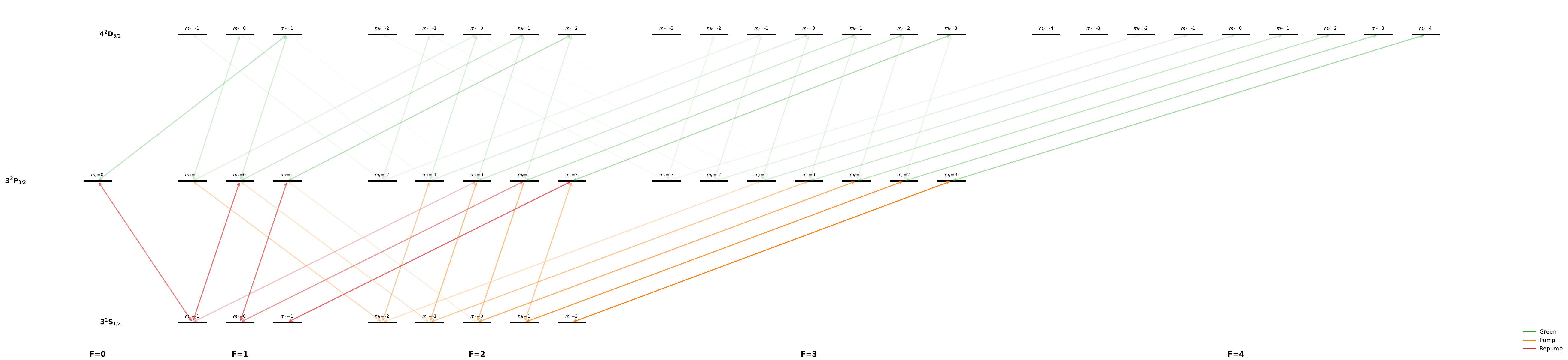}
		\caption{Hyperfine and sublevel resolved laser excitation scheme for $\sigma^+$ polarization. The main 589~nm pump laser is shown in orange, the repump laser shifted by 1.7133~GHz in red, and the 569~nm green laser in green.}
		\label{fig::level_scheme_polychromatic_excitationcascade}
		
		\vspace{0.5cm}
		
		\includegraphics[width=0.95\textwidth]{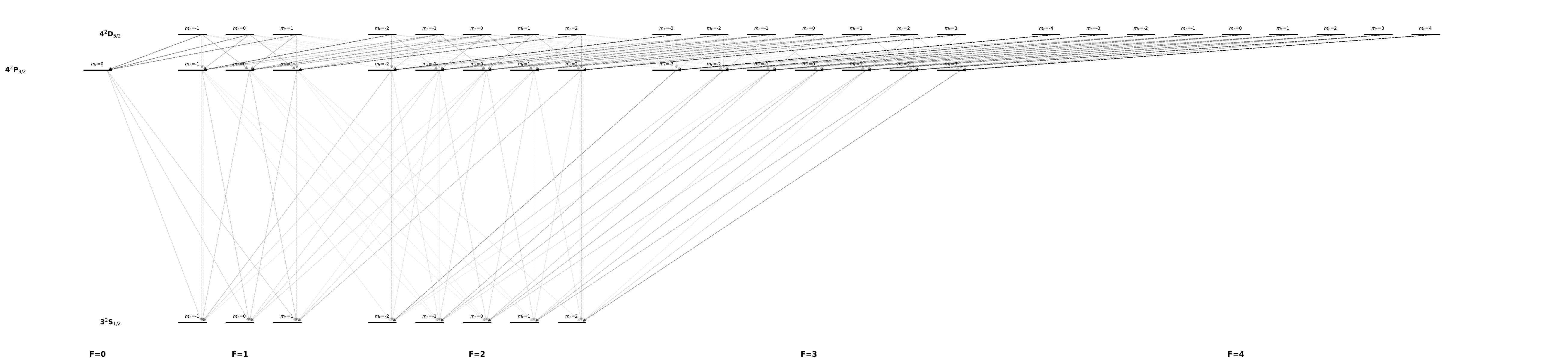}
		\caption{Hyperfine and sublevel resolved decay cascade relevant to the 330~nm emission.}
		\label{fig::level_scheme_polychromatic_decaycascade}
	\end{figure*}
	
	\paragraph{Photon detection}
	For guide star observation, we practically do not resolve polarization and detect the aforementioned range of wavelengths. The relevant emission rate is then
	\begin{align}
		\psi_{\lambda,\delta\lambda}(\Omega) = \sum_{\xi} \int_{k_\mathrm{min}}^{k_\mathrm{max}} dk \, k^2 \, \Gamma(\mathbf{k}, \xi)
	\end{align}
	where we defined spherical coordinates for the wavevector, where $k$ is the wavenumber and $\Omega$ is the solid angle defined by emission angle $\theta,\phi$ such that
	\begin{align}
		\mathbf{k} = k\begin{pmatrix}
			\cos(\phi)\sin(\theta)
			\\
			\sin(\phi)\sin(\theta)
			\\
			\cos(\theta)
		\end{pmatrix} \,.
	\end{align}
	Noting that $\boldsymbol{\epsilon}_{\mathbf{k}\xi}$ only depends on $\Omega$ and $\xi$, and using the identity
	\begin{align}
		\sum_\xi \left(\boldsymbol{\epsilon}^*_{\Omega\xi} \cdot {\mathbf{d}}^*_d \right) \left({\mathbf{d}}_{d'} \cdot \boldsymbol{\epsilon}_{\Omega\xi} \right) &= \mathbf{d}^*_d \cdot P_\perp(\hat{\Omega}) \cdot {\mathbf{d}}_{d'} \,,
	\end{align}
	with $P_\perp(\hat{\Omega}) = \mathbb{I} - \hat{\Omega}\hat{\Omega}^T$ and $\hat{\Omega} = \frac{\mathbf{k}}{|\mathbf{k}|}$, we then get
	\begin{widetext}
		\begin{align}
			\psi_{\lambda,\delta\lambda}(\Omega)
			&= \sum_{d,d'\in \mathrm{decays}} \frac{\omega_d^3}{8 \pi^2 \hbar\epsilon_0 c^3} \mathbf{d}^*_d \cdot P_\perp(\hat{\Omega}) \cdot {\mathbf{d}}_{d'}  \mathrm{Tr}\left[ \rho_i \sigma^+_{d'} \sigma^-_d \right] \delta_{\omega_d, \omega_{d'}} \Theta_{\omega_d \in [\omega_\mathrm{min}, \omega_\mathrm{max}]} \label{eq::fluorescence_op_gamma}
		\end{align}
	\end{widetext}
	The formula can be written in terms of state populations by noting that $\mathrm{Tr}\left[ \rho_i \sigma^+_{d'} \sigma^-_d \right]=\bra{e(d)}\rho_i\ket{e(d)}\delta_{g(d),g(d')}$. In the case where there are no two transitions with the same energy, we further have $\delta_{\omega_d,\omega_{d'}}=\delta_{dd'}$, such that cross-decay interference vanishes. Eq.~\eqref{eq::fluorescence_op_gamma} then reduces exactly to Eq.~\eqref{eq::emission_simple} derived from the simple approach in Sec.~\ref{sec::simple}, with
	\begin{align}
		g_{p(d)}(\theta) = \frac{3}{2} \frac{\mathbf{d}^*_d \cdot P_\perp(\hat{\Omega}) \cdot {\mathbf{d}}_{d}}{|\mathbf{d}_{d}|^2} \,.
	\end{align}
	
	The return flux in Eq.~\eqref{eq::fluorescence_op_gamma} can further also be expressed as
	\begin{align}
		\psi_{\lambda,\delta\lambda}(\Omega) =  \mathrm{Tr}\left[ \rho_i \hat{F}_{\lambda,\delta\lambda} \right]
	\end{align}
	in terms of the fluorescence operator
	\begin{widetext}
		\begin{align}
			\hat{F}_{\lambda,\delta\lambda} = \sum_{d,d'\in \mathrm{decays}} \frac{\omega_d^3}{8 \pi^2 \hbar\epsilon_0 c^3}\left(\mathbf{d}^*_d \cdot P_\perp(\hat{\Omega}) \cdot {\mathbf{d}}_{d'}\right)  \delta_{\omega_d, \omega_{d'}} \Theta_{\omega_d \in [\omega_\mathrm{min}, \omega_\mathrm{max}]} \,, \label{eq::fluor_op_app_alternative}
		\end{align}
	\end{widetext}
	Interestingly, this equation is almost identical to Eq.~\eqref{eq::fluor_op_app} derived from the steady-state fluorescence approach. The main difference is the appearance of a strict energy equality rule for the transition interference, encoded in the  $\delta_{\omega_d, \omega_{d'}}$ in Eq.~\eqref{eq::fluorescence_op_gamma}. This strict energy equality criterion arises from the long-time limit in the approach here, which prevents interference of photons of different energy. However, its appearance in the emission formula is tied to our approach from perturbation theory of a fixed state without accounting for its actual decay, which leads to infinitely sharp emission from a transition. These effects are covered in the approach in Appendix~\ref{eq::return_flux_viaSpectrum} and the approximations there are likely more applicable. We therefore use the expression derived there. We did, however, also perform benchmark tests with the Eq.~\eqref{eq::fluor_op_app_alternative} version and did not find significant deviations. Interference terms therefore do not play a significant role for the guide star scenario and could in principle also be neglected.
	
	\section{Level scheme illustrations}\label{app:level_illu}
	Fig.~\ref{fig::level_scheme_polychromatic_excitationcascade} and Fig.~\ref{fig::level_scheme_polychromatic_decaycascade} show the sublevel resolved level schemes with relevant levels for the laser excitation and decay cascade producing the 330~nm emission, respectively.
	
	\section{Simulation parameters}\label{app:params}
	In Table~\ref{tab:parameters_poly_NEW},
	we tabulate the simulation parameters used for the results in the paper. Table~\ref{tab:transmission_at89km_NEW} further shows the assumed atmospheric transmission values at the different wavelengths.
	\begin{table}[t]
		\centering
		\begin{tabular}{lll}
			\toprule
			& Parameter & Value \\
			\midrule
			Polarization (pump) & $\epsilon_\mathrm{pump}$ & $\sigma^+$ \\
			Polarization (repump) & $\epsilon_\mathrm{repump}$ & $\sigma^+$ \\
			Polarization (green) & $\epsilon_\mathrm{green}$ & $\sigma^+$ \\
			Repump fraction & $q_\mathrm{y}$ & {$0.15$} \\
			Green fraction & $q_\mathrm{g}$ & {$0.5$} \\
			Magnetic field strength & $B$ & {$0.22\,\mathrm{G}$} \\
			Magnetic field zenith angle & $\theta_B$ & {$65.4\,^\circ$} \\
			Magnetic field azimuth angle & $\phi_B$ & {$-4.8\,^\circ$} \\
			Atomic temperature & $T$ & $185\,\mathrm{K}$ \\
			Velocity-changing collision rate & $\gamma_\mathrm{vcc}$ & $28.6\,\mathrm{kHz}$ \\
			Exchange relaxation rate & $\gamma_\mathrm{ex}$ & $132\,\mathrm{Hz}$ \\
			Emission direction & $(\theta_\mathrm{em},\phi_\mathrm{em})$ & $(0^\circ, 0^\circ)$ \\
			Laser linewidth & $\gamma_\mathrm{laser} / \pi$ & $3\,\mathrm{MHz}$ \\
			Mesospheric sodium column density & $\rho_\mathrm{A}^\mathrm{Na}$ & {$4\cdot10^{13}\frac{1}{\mathrm{m}^2}$}\\
			\bottomrule
		\end{tabular}
		\captionof{table}{Simulation parameters for the polychromatic LGS simulations in Sec.~\ref{sec::results}. The monochromatic benchmark in Sec.~\ref{sec:benchmark} uses the same parameters without the green laser applied. The parameters are motivated by typical conditions at Paranal observatory (magnetic angles for laser at zenith) and previously optimized monochromatic laser properties \cite{Holzlohner2010a,Moussaoui2009,Holzloehner2010}.}
		\label{tab:parameters_poly_NEW}
	\end{table}
	\begin{table}[htbp]
		\centering
		\caption{One-way atmospheric transmissions at zenith assumed in the simulations \cite{Hellemeier2026}.}
		\label{tab:transmission_at89km_NEW}
		\begin{tabular}{cccccc}
			\toprule
			$589\,\mathrm{nm}$ & $569\,\mathrm{nm}$ & $330\,\mathrm{nm}$ & $1138\,\mathrm{nm}$ & $2206\,\mathrm{nm}$ & $2338\,\mathrm{nm}$ \\
			\midrule
			0.89 & 0.89 & 0.51 & {0.91} & {0.96} & 0.89 \\
			\bottomrule
		\end{tabular}
	\end{table}
	
	\bibliographystyle{apsrev4-2}
	\bibliography{library.bib}
	
\end{document}